\documentclass[a4paper,11pt]{article}
\pdfoutput=1
\usepackage{jheppub}
\usepackage{amsmath,amssymb,amsfonts}
\usepackage{amsthm,mathtools,booktabs}
\usepackage{microtype}
\usepackage{tikz}
\usetikzlibrary{arrows.meta,decorations.markings,calc,positioning}
\usepackage{hyperref}

\theoremstyle{definition}
\newtheorem{theorem}{Theorem}
\newtheorem{lemma}{Lemma}
\newtheorem{prop}{Proposition}
\newtheorem{cor}{Corollary}
\newenvironment{demonstration}[1][Proof]{\begin{proof}[#1]}{\end{proof}}

\definecolor{rbred}{rgb}{.66,.10,.12}
\definecolor{rbblue}{rgb}{.10,.23,.50}
\definecolor{wickgray}{gray}{.42}
\tikzset{
 qdiagram/.style={x=1pt,y=1pt,font=\footnotesize,inner sep=1pt,outer sep=0pt,
                  line width=.55pt,line cap=round,line join=round},
 midwayarrow/.style={postaction={decorate},decoration={markings,
          mark=at position #1 with {\arrow{Stealth[length=4.6pt,width=3.4pt]}}}},
 midwayarrow/.default=.57,
 redline/.style={draw=rbred,midwayarrow=#1},redline/.default=.57,
 blueline/.style={draw=rbblue,midwayarrow=#1},blueline/.default=.57,
 blackline/.style={draw=black,midwayarrow=#1},blackline/.default=.57,
 cutline/.style={draw=wickgray,dash pattern=on 1.7pt off 1.7pt},
 dotv/.style={circle,fill=black,inner sep=0pt,minimum size=2.65pt},
 sqv/.style={rectangle,fill=black,inner sep=0pt,minimum size=3.5pt},
 opv/.style={circle,draw=black,fill=white,inner sep=0pt,minimum size=3pt},
 region/.style={draw=black!60,thin,rounded corners=4pt,dash pattern=on 2pt off 1.7pt},
 ruleline/.style={draw=black!65,line width=.32pt}}
\newcommand{\vdotat}[2]{\node[dotv] (#1) at (#2) {};}
\newcommand{\vmarkat}[2]{\node[sqv] (#1) at (#2) {};}
\newcommand{\vat}[3]{\node[#2,outer sep=1.55pt] at (#1) {$#3$};}
\newcommand{\blackedge}[2]{\draw[blackline] (#1)--(#2);}
\newcommand{\rededge}[2]{\draw[redline] (#1)--(#2);}
\newcommand{\blueedge}[2]{\draw[blueline] (#1)--(#2);}
\newcommand{\cutedge}[2]{\draw[cutline] (#1)--(#2);}
\newcommand{\ii}{\mathrm i}
\newcommand{\dd}{\mathrm d}
\newcommand{\ind}{\mathbf{1}}
\newcommand{\ad}{\operatorname{ad}}
\newcommand{\LE}{\operatorname{LE}}
\newcommand{\sink}{\operatorname{Sink}}
\newcommand{\act}{\mathbin{\triangleleft}}
\newcommand{\eps}{\varepsilon}
\newcommand{\wk}{\mathbin{\diamond}}
\newcommand{\ex}{\exp_{\diamond}}
\newcommand{\linv}{^{\diamond-1}}
\newcommand{\T}{\mathsf{T}}
\newcommand{\N}{\mathsf{N}}
\newcommand{\UU}{\mathsf{U}}
\newcommand{\Ds}{\mathcal D}
\newcommand{\Sp}{\mathcal S}
\newcommand{\Ri}{\mathcal R}
\newcommand{\bchar}{\mathsf b}
\newcommand{\rchar}{\mathsf r}
\newcommand{\ee}{\widetilde e}
\newcommand{\redg}{\widehat G}
\newcommand{\Gr}{G|_A}
\newcommand{\Gb}{G|_B}
\newcommand{\V}{V(G)}
\newcommand{\E}{E(G)}
\newcommand{\eb}{E_{\rm B}(G)}
\newcommand{\er}{E_{\rm R}(G)}
\newcommand{\WB}{\mathcal W}
\newcommand{\Av}[1]{\langle #1\rangle}
\newcommand{\allblue}{\ind_{\{\er=\varnothing\}}}

\title{Magnus Weights from Observable Causality}

\author[a]{Li Guo}
\author[b]{and Sungsoo Kim}
\affiliation[a]{Department of Mathematics and Computer Science,\\
Rutgers University, Newark, NJ 07102, U.S.A.}
\affiliation[b]{Department of Physics and Astronomy, Seoul National University,\\
1 Gwanak-ro, Gwanak-gu, Seoul 08826, Korea}

\emailAdd{liguo@rutgers.edu}
\emailAdd{sooo4017@snu.ac.kr}

\abstract{The Magnusian, the logarithm of the time-evolution operator, involves every interaction in a time interval. An observable inside the interval involves only the earlier ones. Varying it with respect to a later interaction thus gives zero. We show that these zeros, imposed graph by graph, bootstrap the Magnusian at every loop order. One zero per connected graph with an edge, at the tail of any arrow, fixes its Magnus weight, and no other weights would do. A Hopf-algebra coaction on marked graphs gives the responses, and a Maurer--Cartan equation relates them. Loop graphs have even more zeros than causality needs. For a single observable only an odd number of retarded lines can leave an interaction. In a product of observables this rule holds graph by graph precisely when the product fits on one timefold. In any order a sum over unions of retarded paths between the observables gives every coefficient. We check these results from oscillator correlators to a six-point out-of-time-order amplitude.}

\begin{document}
\maketitle
\flushbottom

\bibliographystyle{utphys-modified}
\renewcommand*{\bibfont}{\footnotesize}
\setcounter{footnote}{0}

\section{Introduction}

Once we know the Magnusian for a given time interval, we can compute the change in any observable over the same interval. The Magnusian is simply the logarithm of the time-evolution operator~\cite{Magnus,Blanes,Diagrammar,GonzoMogull} or, in the scattering limit, of the $S$-matrix~\cite{Damgaard,Kim,KimSteinhoff,Brandhuber,KimRel,KimUnitarity}. A natural question is how to compute the Magnusian itself. Just as we draw Feynman diagrams for the Dyson series, we can draw Magnus diagrams for the Magnus series. Each connected diagram comes with a numerical weight, often called the Murua coefficient~\cite{Kim,Diagrammar,Murua}. We call it the Magnus weight, as we will show that we need not start from Murua's formula.

One way to find these weights is to keep track of the nested commutators in the Magnus series. We can also compute them directly from the diagrams by contracting edges, even at loop level~\cite{Diagrammar,Hopf}. Brandhuber et al.~\cite{ClassicalLimit} fix the tree weights by combining edge contraction with a signed sum over orientations and a single-vertex normalization, and give a formula for loop graphs. MacDonald~\cite{MacDonald} obtains the weights of directed trees by summing over cones in proper-time space selected by the causal ordering of the vertices.

Keeping in mind that we set out to compute the Magnusian to study the time evolution of observables, we may as well ask how much we can learn about the Magnusian from the time evolution of observables. In Ref.~\cite{Kim}, the classical eikonal was first obtained by computing the impulse and subtracting the iterations order by order. As it turns out, we need not compute the change in any observable.

The Magnusian $\Omega=\log U$ involves every interaction in the time interval. An observable inside the interval involves only the earlier ones. If we add a source $J$ for an operator $O$ to the Hamiltonian, we find
\begin{align}
 \ii\hbar\,e^{-\Omega}\,\frac{\delta e^{\Omega}}{\delta J(t)}
  &=U(t,t_0)^{-1}\,O(t)\,U(t,t_0),\label{eq:insert}\\
 \frac{\delta}{\delta J(t')}\left(e^{-\Omega}\,
  \frac{\delta e^{\Omega}}{\delta J(t)}\right)&=0,\qquad t'>t.\label{eq:boot}
\end{align}
The left side of Eq.~\eqref{eq:insert} contains all of $\Omega$, but the right side knows only the evolution up to $t$. The zero in Eq.~\eqref{eq:boot} is thus an equation for $\Omega$. Imposed graph by graph, it fixes each Magnus weight from those of the subgraphs. We can thus bootstrap the Magnusian from a single vertex, at any loop order. Causality of the observables already requires the zero on each graph, as we show in Sec.~\ref{sec:two}.

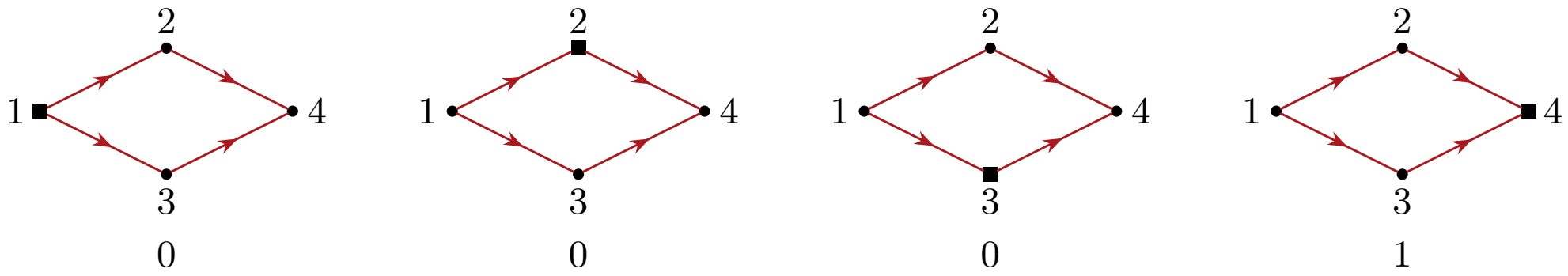
\begin{figure}[htbp]
\centering
\begin{tikzpicture}[qdiagram]
 \foreach \m/\val/\x in {1/0/0,2/0/98,3/0/196,4/1/294}{
 \begin{scope}[xshift=\x pt]
  \foreach \v/\pos/\lab in {1/{0,0}/left,2/{30,15}/above,3/{30,-15}/below,4/{60,0}/right}{
   \ifnum\v=\m \vmarkat{n\v}{\pos}\else\vdotat{n\v}{\pos}\fi
   \vat{n\v}{\lab=1pt}{\v}}
  \rededge{n1}{n2}\rededge{n1}{n3}\rededge{n2}{n4}\rededge{n3}{n4}
  \node at (30,-34) {$\val$};
 \end{scope}}
\end{tikzpicture}
\caption{\label{fig:causal}The response of $D$ at each marked vertex, evaluated with the Magnus weights.}
\end{figure}

We can see how this works in the one-loop graph $D$ of Fig.~\ref{fig:causal}. Each arrow points forward in time, and each red line has the later operator on the left. The observable can also be expanded in Magnus diagrams, with the operator at one vertex $v$, which we mark with a square. We call its coefficient the response and write $H_\alpha(G;v)$ for trial weights $\alpha$.

Suppose we already know the Magnus weights $\omega$ on all proper subgraphs of $D$. Leaving only $\alpha(D)$ undetermined, we find
\begin{equation}\label{eq:Dresp}
 H_\alpha(D;1)=H_\alpha(D;2)=H_\alpha(D;3)=-\tfrac16-\alpha(D),\qquad
 H_\alpha(D;4)=H_\alpha(D;1)+1 .
\end{equation}
The last response exceeds the others by one, whatever weight we try. Since vertices 1, 2 and 3 each have a line to a later vertex, the first three responses must vanish. Imposing any one of these conditions gives\footnote{For connected $G$ the coefficient in $\Omega=\log U$ is $(-1)^{|V(G)|+1}\omega(G)$ (Sec.~\ref{ss:response}). For $D$ it is $+1/6$.}
\begin{equation}\label{eq:Dfix}
 \omega(D)=-\tfrac16,\qquad H_\omega(D;4)=1 .
\end{equation}

Had we been interested in the observable at vertex 1, we would hardly have bothered to draw the first diagram in Fig.~\ref{fig:causal}.\footnote{See Refs.~\cite{SK,Keldysh,Kamenev,Weinberg,Musso,DF,Hawkins} for causal response and Refs.~\cite{CaronHuot,Jakobsen,Biswas} for applications to scattering.} We know that $H_\omega(D;1)=0$ even before we know $\omega(D)$. We can use the weight to check the cancellation, or we can use the cancellation to find the weight.

The key was to mark a vertex. A coaction tells us where the mark goes when we contract edges. Extending the contraction of Ref.~\cite{Hopf} to marked graphs, we can write down the response for any trial weights, and a Maurer--Cartan equation appears on its own. It is the graph version of the Glaser--Lehmann--Zimmermann relation~\cite{GLZ} and relates any two marks, just as in Eq.~\eqref{eq:Dresp}. All we put in is causality. For multiplicative weights with unit weight for a single vertex, one zero per connected graph with an edge, at any vertex with an outgoing line, fixes all the weights, and only the Magnus weights have all the zeros (Theorem~\ref{thm:rec}).

With only the zeros of causality put in, the Maurer--Cartan equation forces every response that survives to be plus or minus one (Sec.~\ref{ss:peel}). Two rules decide what survives, just as in the Schwinger--Keldysh formalism~\cite{SK,Keldysh,Kamenev}. By reachability, every interaction must lead to the observable. By the selection rule, all lines leaving an interaction must have the same color. Suppose the line from 1 to 2 in Fig.~\ref{fig:causal} is blue, with the later operator on the right. Every vertex still leads to vertex 4, yet the response vanishes. Causality alone did not ask for this zero. In the black--cut basis, where we split each line into its retarded (black) and symmetric (cut) parts, the selection rule becomes the odd rule: only an odd number of black lines can leave an interaction.

\begin{figure}[htbp]
\centering
\begin{tikzpicture}[qdiagram]
 \begin{scope}[yshift=-46pt]
 \vmarkat{b}{0,0}\vdotat{u}{30,0}\vmarkat{a}{62,14}\vmarkat{c}{62,-14}
 \blackedge{b}{u}\blackedge{u}{a}\blackedge{u}{c}
 \vat{b}{left=1pt}{b}\vat{a}{right=1pt}{a}\vat{c}{right=1pt}{c}
 \vat{u}{above=2pt}{u}
 \end{scope}
 \foreach \x/\order/\j in {106/{O_aO_bO_c}/0,256/{O_aO_cO_b}/1}{
 \begin{scope}[xshift=\x pt]
  \node at (58,4) {$(\ifnum\j=0 a\else b\fi)\quad \order$};
  \node at (58,-94) {\ifnum\j=0 $\WB_{abc}=\tfrac14+\tfrac14=\tfrac12$\else $\WB_{acb}=\tfrac14-\tfrac14=0$\fi};
  \begin{scope}[yshift=-66pt,x=1.4pt]
  \draw[ruleline,->] (0,-6)--(0,52) node[left] {$t$};
  \draw[ruleline,->] (0,-4)--(84,-4);
  \draw[cutline] (0,21)--(81,21);
  \node[anchor=east] at (-1,21) {$t_u$};
  \vmarkat{fa}{11,33}
  \ifnum\j=0
   \vmarkat{fb}{40,10}\vmarkat{fc}{69,43}
   \draw (fa)--(fb)--(fc);
   \draw[line width=1.45pt] (3,-10)--(19,-10) (61,-10)--(77,-10);
   \vat{fb}{below=1pt}{b}
  \else
   \vmarkat{fb}{69,10}\vmarkat{fc}{40,43}
   \draw (fa)--(fc)--(fb);
   \draw[line width=1.45pt] (3,-10)--(48,-10);
   \vat{fb}{right=2pt}{b}
  \fi
  \vat{fa}{above=1pt}{a}\vat{fc}{above=1pt}{c}
  \end{scope}
 \end{scope}}
\end{tikzpicture}
\caption{\label{fig:lead}Each term places $u$ in the evolution of $O_a$ or $O_c$. Bars mark the runs.}
\end{figure}
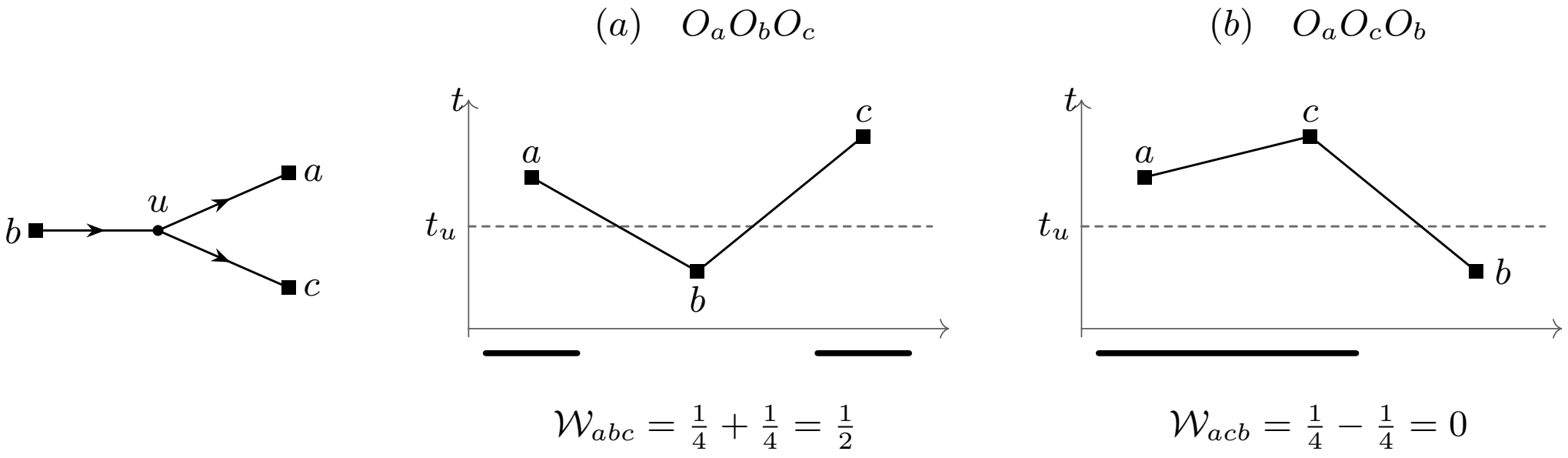

We would now like to know how these rules extend to a general correlator. A correlator can be expanded in the same graphs, with one marked vertex for each operator. Reachability extends. Every interaction must lead to at least one of the operators (Theorem~\ref{thm:words}). The selection rule, however, does not always hold. Some of the graphs that it forbids survive, and others still vanish. For example, the odd rule forbids the graph in Fig.~\ref{fig:lead} in both $O_aO_bO_c$ and $O_aO_cO_b$, since two black lines leave $u$. Yet only the second one vanishes.

There is a rule for this as well. We count the runs, the groups of neighboring operators that are all later than the interaction. In $O_aO_cO_b$ the two later operators form one run. In $O_aO_bO_c$ the earlier $O_b$ keeps them apart, and they form two. Each run gives one term. How many runs there can be depends only on the times and the order of the operators, so we know what to expect before we draw any graph. The odd rule holds for all graphs precisely when there is never more than one run, so that the product fits on one timefold (Theorem~\ref{thm:onefold}). With at most two runs the terms cancel or add up to a power of two, up to a phase (Theorem~\ref{thm:binary}). With three we can find a three, but only if black paths between the operators meet at an interaction. In general a sum over unions of these paths gives every coefficient (Corollary~\ref{cor:anyruns}).

In Sections~\ref{sec:operators} and~\ref{sec:algebra} we introduce observables through sources and follow the mark through graph contraction to the response. In Section~\ref{sec:two} we reconstruct the Magnus weights from causality. In Sections~\ref{sec:causality} and~\ref{ss:sink} we ask which interactions the observable sees. In Section~\ref{sec:words} we follow the runs in a product of observables. Section~\ref{sec:example} checks these rules on an oscillator, a scalar field, the squared commutator and an out-of-time-order amplitude. Appendix~\ref{app:algorithm} evaluates general words, Appendix~\ref{app:prop1} proves Proposition~\ref{prop:root} on formal graphs and Appendix~\ref{app:cuts} derives the cuts in the amplitude.

\section{The Magnus expansion and observables}\label{sec:operators}

We work in the interaction picture and denote the reference evolution by a bar. The Magnus expansion~\cite{Magnus} of the evolution operator reads
\begin{equation}\label{eq:mag}
 U=U(T,t_0)=e^\Omega,\qquad \chi=\ii\hbar\Omega,\qquad
 \dot\Omega=\sum_{r\ge0}\frac{B_r}{r!}\ad_\Omega^r
       \frac{\bar H_I(T)}{\ii\hbar},
\end{equation}
where
\begin{equation}
 \ii\hbar\,\partial_t U(t,t_0)=\bar H_I(t)\,U(t,t_0),\qquad
 U(t_0,t_0)=1,\qquad \ad_XY=[X,Y],\qquad B_1=-\tfrac12 .
\end{equation}
We use formal series with Bernoulli numbers $B_r$.

\begin{figure}[htbp]
\centering
\begin{tikzpicture}[qdiagram]
 \foreach \y/\tag in {0/0,-46/1}{
 \begin{scope}[yshift=\y pt]
 \node[anchor=east] at (0,0) {\ifnum\tag=0 $\ii\hbar\,\delta_a U$\else $\Ri_a$\fi};
 \ifnum\tag=0
  \draw[blackline] (11,0)--(90,0);
  \draw[blackline] (90,0)--(172,0);
  \node[anchor=base] at (50,7) {$U(t_a,t_0)$};\node[anchor=base] at (131,7) {$U(T,t_a)$};
  \node[anchor=base] at (90,7) {$\bar O_a$};
  \vdotat{ini}{11,0}\vdotat{fin}{172,0}
  \node[anchor=base] at (11,-12) {$t_0$};\node[anchor=base] at (172,-12) {$T$};\node[anchor=base] at (90,-12) {$t_a$};
 \else
  \draw[blackline] (11,-4)--(90,-4);
  \draw[blackline] (90,4)--(11,4);
  \draw (90,4)--(90,-4);
  \draw[draw=black!55,dash pattern=on 2.5pt off 1.9pt,
        postaction={decorate},decoration={markings,
        mark=at position .257 with {\arrow{Stealth[length=4.6pt,width=3.4pt]}},
        mark=at position .766 with {\arrow{Stealth[length=4.6pt,width=3.4pt]}}}]
        (90,-4)--(168,-4) arc[start angle=-90,end angle=90,radius=4pt]--(90,4);
  \node[anchor=base] at (50,10) {$U^{-1}(t_a,t_0)$};
  \node[anchor=base] at (50,-17) {$U(t_a,t_0)$};
  \node[anchor=base] at (90,10) {$\bar O_a$};\node[anchor=base] at (90,-17) {$t_a$};
  \node[anchor=base] at (131,10) {$1$};
 \fi
 \vmarkat{ins}{90,0}
 \end{scope}}
\end{tikzpicture}
\caption{\label{fig:source}The source marks the insertion at $t_a$. We suppress the subscript $J$.}
\end{figure}
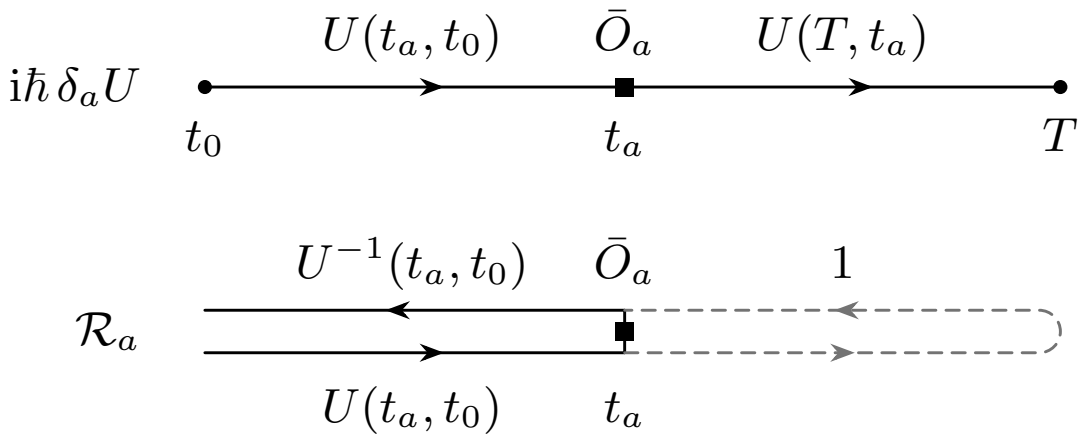

To insert an observable, we add a source for each operator to the Hamiltonian, keeping the operators and reference contractions fixed,
\begin{equation}
 \bar H_I(t)\longrightarrow\bar H_I(t)+\sum_a J_a(t)\,\bar O_a(t),\qquad
 U\longrightarrow U_J,\qquad \delta_a=\frac{\delta}{\delta J_a(t_a)} .
\end{equation}
Varying the source inserts the operator into the evolution. In the response the evolution after the insertion cancels (Fig.~\ref{fig:source}),
\begin{align}
 \ii\hbar\,\delta_a U_J&=U_J(T,t_a)\,\bar O_a(t_a)\,U_J(t_a,t_0),\nonumber\\
 \Ri_a&=\ii\hbar U_J^{-1}\delta_a U_J \nonumber\\
      &=U_J(t_a,t_0)^{-1}\bar O_a(t_a)U_J(t_a,t_0)\label{eq:source}\\
      &=\sum_{r\ge0}\frac{(-1)^r}{(r+1)!}
        \ad_{\Omega_J}^{r}(\delta_a\chi_J).\label{eq:dexp}
\end{align}
Differentiating the exponential gives Eq.~\eqref{eq:dexp}.

Varying the source once more at a different time, we obtain the Maurer--Cartan equation, or the Glaser--Lehmann--Zimmermann (GLZ) relation~\cite{GLZ,DF},
\begin{equation}\label{eq:glz}
 \delta_b\Ri_a-\delta_a\Ri_b=\frac{[\Ri_a,\Ri_b]}{\ii\hbar}.
\end{equation}
By Eq.~\eqref{eq:source}, varying the source after the insertion gives zero. Only one term on the left survives, and we find
\begin{equation}\label{eq:ret}
 \delta_b\Ri_a=\Theta(t_a-t_b)\frac{[\Ri_a,\Ri_b]}{\ii\hbar}.
\end{equation}
Since each response is just the operator itself at zero coupling and source, this fixes the retarded products order by order, up to local terms at coincident points~\cite{DF}. We repeat the argument graph by graph in Sec.~\ref{ss:peel}, using Eq.~\eqref{eq:flat} in place of Eq.~\eqref{eq:glz}.

For the change of a fixed operator over the whole interval, we perturb the Hamiltonian by the commutator of the two and find
\begin{equation}\label{eq:impulse}
 U^{-1}OU-O=\ii\hbar U^{-1}\left.\partial_\lambda U_\lambda\right|_{\lambda=0}
 =\int_{t_0}^T\!\dd t\,U(t,t_0)^{-1}\,
    \frac{[O,\bar H_I(t)]}{\ii\hbar}\,U(t,t_0) ,
\end{equation}
where
\begin{equation}
 \ii\hbar\,\partial_t U_\lambda(t,t_0)
 =\left(\bar H_I(t)+\lambda\,\frac{[O,\bar H_I(t)]}{\ii\hbar}\right)U_\lambda(t,t_0),\qquad
 O=\bar O_a(T) .
\end{equation}
The second equality follows from Eq.~\eqref{eq:source}, while the integrand is simply the time derivative of the evolved operator. For a particle in a potential, taking the free momentum inserts the force.

\paragraph{Wightman kernels.}\label{ss:field}
We use linear bosonic fields with central Wick contractions and commuting vertex coefficients. We draw each arrow from the earlier to the later vertex in either order of multiplication,
\begin{equation}\label{eq:rb}
 R_{uv}=\Theta(t_v-t_u)W_{vu},\qquad B_{uv}=\Theta(t_v-t_u)W_{uv},
 \qquad \hbar W_{vu}=\Av{\bar\Phi_v\bar\Phi_u}_0 .
\end{equation}
The later operator is on the left for red and on the right for blue.%
\footnote{We interchange the colors of Ref.~\cite{Hopf}, Eq.~(8.1), keeping the time arrow.} Reading the product from right to left, we follow the arrows of $\redg$, obtained by reversing the blue arrows of $G$ and dropping the colors. Equivalently, we use the symmetric and retarded parts in Fig.~\ref{fig:kernels},
\begin{equation}\label{eq:cutblack}
 C_{\to}=\frac{R+B}{2},\qquad G_{\rm black}=\frac{R-B}{\ii} .
\end{equation}
We call the symmetric part a cut. It retains the time ordering and carries no positive-energy restriction.

\paragraph{Wick products and shots.}
Commuting the annihilation part of $X$ past the creation part of $Y$, we find
\begin{equation}
 {:}e^{\eta X}{:}\,{:}e^{\zeta Y}{:}
 =e^{\hbar\eta\zeta W_{XY}}\,{:}e^{\eta X+\zeta Y}{:},\qquad
 \hbar W_{XY}=\Av{XY}_0 .
\end{equation}
We work on a fixed strict time cell and label vertices, slots and lines to keep Wick multiplicities separate (Fig.~\ref{fig:wick}).
\begin{figure}[htbp]
\centering
\begin{minipage}[b]{.475\linewidth}
\centering
\resizebox{\linewidth}{!}{%
\begin{tikzpicture}[qdiagram]
\foreach \y/\col/\sgn/\name in {0/redline/+/R,-25/blueline/-/B}{
 \begin{scope}[yshift=\y pt]
  \node[anchor=east] at (-9,0) {$\name$};
  \foreach \x/\style in {0/\col,66/cutline,152/blackline}{
   \begin{scope}[xshift=\x pt]
   \vdotat{v}{0,0}\vdotat{w}{38,0}
   \draw[\style] (v)--(w);
   \end{scope}}
  \node at (52,0) {$=$};\node at (127,0) {$\sgn\,\dfrac{\ii}{2}$};
 \end{scope}}
 \foreach \x/\sym in {19/{},85/C_{\to},171/G_{\rm black}}{\node at (\x,12) {$\sym$};}
\end{tikzpicture}%
}
\caption{\label{fig:kernels}Symmetric and retarded parts.}
\end{minipage}\hfill
\begin{minipage}[b]{.495\linewidth}
\centering
\resizebox{\linewidth}{!}{%
\begin{tikzpicture}[qdiagram]
 \vdotat{x}{0,0}\vdotat{y}{46,0}
 \draw[thin] (-23,0)--(x) (y)--(69,0);
 \draw (x) to[bend left=30] (y) (x) to[bend right=30] (y);
 \foreach \h in {-3,0,3}{\fill (23,\h) circle (.5pt);}
 \node at (23,14) {$k$};
 \node at (-13,7) {$m-k$};\node at (59,7) {$n-k$};
 \vat{x}{below=2pt}{X}\vat{y}{below=2pt}{Y}
 \node at (86,0) {$\longleftrightarrow$};
 \node[anchor=west] at (102,0) {$\displaystyle
 \frac{(\hbar W_{XY})^k\,{:}X^{m-k}Y^{n-k}{:}}{k!\,(m-k)!\,(n-k)!}$};
\end{tikzpicture}%
}
\caption{\label{fig:wick}Term of order $\eta^m\zeta^n$ with $k$ pairs.}
\end{minipage}
\end{figure}

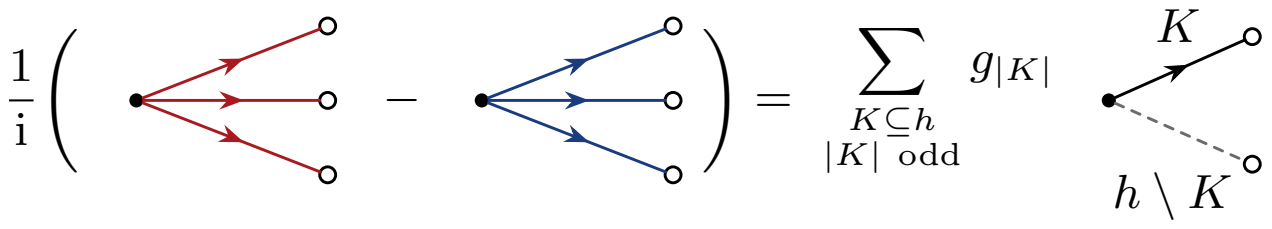
\begin{figure}[htbp]
\centering
\begin{tikzpicture}[qdiagram]
 \node at (1,0) {$\dfrac1{\ii}\Bigg($};
 \foreach \x/\sty in {19/redline,84/blueline}{
  \begin{scope}[xshift=\x pt]
   \vdotat{s}{0,0}
   \foreach \h in {14,0,-14}{\node[opv] (t) at (36,\h) {};\draw[\sty] (s)--(t);}
  \end{scope}}
 \node at (69,0) {$-$};\node at (134,0) {$\Bigg)=$};
 \node at (170,0) {$\displaystyle\sum_{\substack{K\subseteq h\\ |K|\ {\rm odd}}}g_{|K|}$};
 \vdotat{w}{202,0}
 \node[opv] (x) at (229,12) {};\node[opv] (y) at (229,-12) {};
 \blackedge{w}{x}\cutedge{w}{y}
 \node at (215,14) {$K$};\node at (214,-18) {$h\setminus K$};
\end{tikzpicture}
\caption{\label{fig:shot}Only terms with $|K|$ odd survive. Open circles group the target slots.}
\end{figure}

We call the set $h$ of contractions from an earlier interaction to a block of later operators a \emph{shot}~\cite{Diagrammar,Hopf}. In a commutator we move the interaction across the whole block. Hence all lines in the shot change color at once (Fig.~\ref{fig:shot}),
\begin{align}
 \frac{1}{\ii}\left(\prod_{e\in h}R_e-\prod_{e\in h}B_e\right)
 &=\sum_{K\subseteq h}g_{|K|}
   \prod_{e\in K}G_{{\rm black},e}\prod_{e\in h\setminus K}C_{\to,e},\label{eq:shot}\\
 g_{2k+1}&=(-1/4)^k,\qquad g_{2k}=0.\label{eq:gj}
\end{align}

An ordinary product has no such subtraction. The powers of one quarter agree with the undressed black--white factor of Ref.~\cite{Hopf}, Sec.~11, Eq.~(11.21) and Prop.~11.15. There the sign counts edge reversals. Here it comes from the factor of $\ii$ in Eq.~\eqref{eq:cutblack}. The restriction to an odd number of black lines is the Schwinger--Keldysh rule that every vertex carries an odd number of quantum fields, with a factor of one quarter for each extra pair~\cite{Kamenev,CaronHuotHTL}.

For $N$ interactions and $E$ lines, the reduced coefficients omit the factors
\begin{equation}
 \text{red--blue: }\ \hbar^{E-N}\,\ii^{-N},\qquad
 \text{black--cut: }\ \hbar^{E-N} .
\end{equation}
Both also omit symmetry factors, vertex tensors and the final state functional. \emph{Time graphs} are directed acyclic graphs (DAGs) with possible undirected cycles. We retain directed cycles and tadpoles produced by contraction as formal graphs.

\section{Coactions on marked graphs}\label{sec:algebra}

Since we mark vertices to indicate the observables, we need a mathematical description of marked graphs. A coaction gives us one for any vertex of any graph. We extend the contraction coproduct of Ref.~\cite{Hopf} to marked graphs in Sec.~\ref{ss:action} and write down the response in Sec.~\ref{ss:response}. The rest follows on its own. The responses obey a Maurer--Cartan equation for any weights, and from the responses we can read the weights back (Proposition~\ref{prop:biject}). In Section~\ref{sec:two} we put in the zeros of causality and find the Magnus weights.

\subsection{Graph contraction and the mark}\label{ss:action}

We recall the contraction bialgebra $C$ of finite red--blue directed graphs~\cite{Hopf}. The product is disjoint union with unit $1_C=\varnothing$. We write $\bullet$ for the edgeless one-vertex graph. We allow tadpoles and directed cycles and distinguish parallel edges. All graph weights are invariant under relabeling.

For $S\subseteq E(G)$, let $G_S$ be the spanning subgraph with edge set $S$. To obtain $G/S$ we contract each weakly connected component of $G_S$ to a vertex and remove just the edges in $S$. An unselected edge survives even if it becomes a tadpole. With the quotient in the first factor, we write the coproduct, counit and convolution of $f,g\in C^*$ as
\begin{equation}\label{eq:delta}
\begin{aligned}
 \delta(G)&=\sum_{S\subseteq E(G)}(G/S)\otimes G_S,\qquad
 \varepsilon(G)=\mathbf 1_{\{E(G)=\varnothing\}},\\
 (f*g)(G)&=\sum_{S\subseteq E(G)}f(G/S)g(G_S).
\end{aligned}
\end{equation}

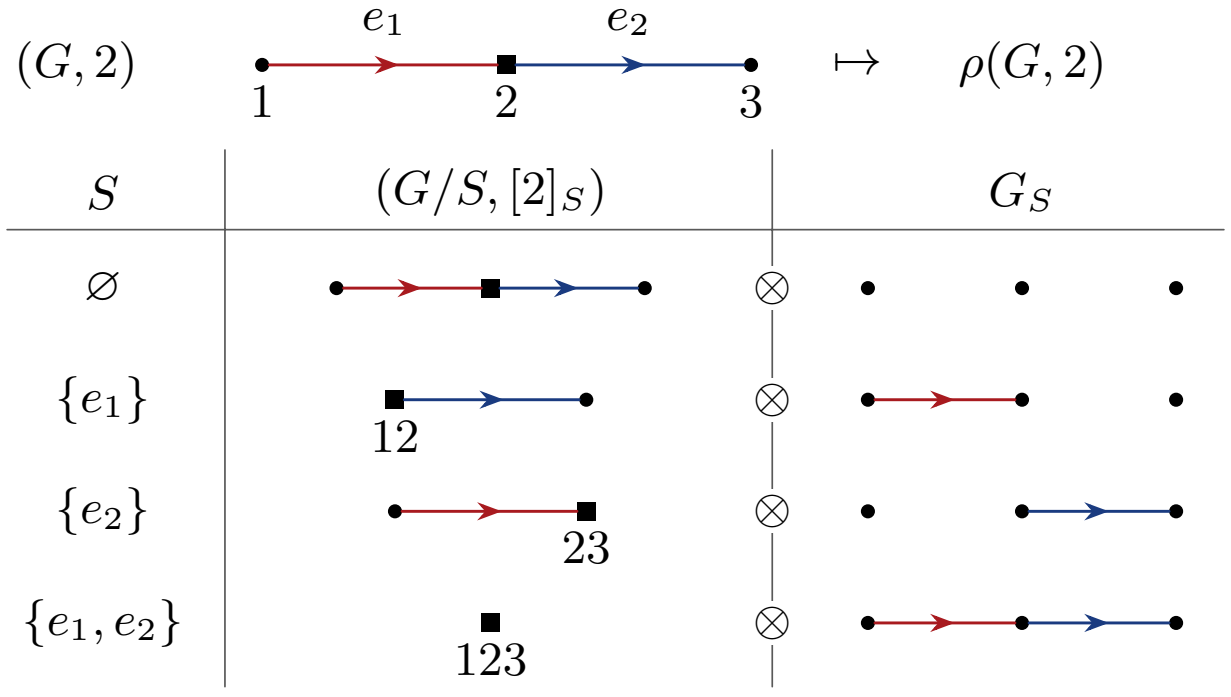
\begin{figure}[htbp]
\centering
\begin{tikzpicture}[qdiagram]
 \node at (13,9) {$(G,2)$};
 \vdotat{a}{48,9}\vmarkat{b}{94,9}\vdotat{c}{140,9}
 \rededge{a}{b}\blueedge{b}{c}
 \vat{a}{below=1.4pt}{1}\vat{b}{below=1.4pt}{2}\vat{c}{below=1.4pt}{3}
 \node at (71,17) {$e_1$};\node at (117,17) {$e_2$};
 \node at (160,9) {$\mapsto$};\node at (193,9) {$\rho(G,2)$};
 \node at (18,-15) {$S$};\node at (91,-15) {$(G/S,[2]_S)$};
 \node at (191,-15) {$G_S$};
 \draw[ruleline] (0,-22)--(229,-22) (41,-7)--(41,-108) (144,-7)--(144,-108);
 \foreach \h/\num/\sel in {-33/0/\varnothing,-54/1/e_1,-75/2/e_2,-96/3/{e_1,e_2}}{
  \begin{scope}[yshift=\h pt]
  \node at (18,0) {$\ifnum\num=0\sel\else\{\sel\}\fi$};
  \node at (144,0) [fill=white] {$\otimes$};
  \vdotat{p}{162,0}\vdotat{q}{191,0}\vdotat{r}{220,0}
  \ifodd\num\rededge{p}{q}\fi
  \ifnum\num>1\blueedge{q}{r}\fi
  \ifcase\num
   \vdotat{l}{62,0}\vmarkat{m}{91,0}\vdotat{n}{120,0}
   \rededge{l}{m}\blueedge{m}{n}
  \or
   \vmarkat{m}{73,0}\vdotat{n}{109,0}\blueedge{m}{n}
   \vat{m}{below=1.4pt}{12}
  \or
   \vdotat{m}{73,0}\vmarkat{n}{109,0}\rededge{m}{n}
   \vat{n}{below=1.4pt}{23}
  \or
   \vmarkat{m}{91,0}\vat{m}{below=1.4pt}{123}
  \fi
  \end{scope}}
\end{tikzpicture}
\caption{\label{fig:coaction}The mark follows vertex $2$ in the quotient. The extraction $G_S$ retains all three vertices.}
\end{figure}

Suppose now that we mark $v$ in $G$. In $G/S$ we simply mark the vertex $[v]_S=q_S(v)$, where $q_S:V(G)\to V(G/S)$ is the quotient map. On the space $M$ spanned by \emph{pointed graphs} $(G,v)$, this gives a right $C$-coaction~\cite[Def.~1.6.2]{Montgomery},
\begin{equation}\label{eq:rho}
 \rho:M\longrightarrow M\otimes C,\qquad
 \rho(G,v)=\sum_{S\subseteq E(G)}(G/S,[v]_S)\otimes G_S .
\end{equation}
In Fig.~\ref{fig:coaction}, contracting $e_1$ takes the mark from $2$ to $12$. Contracting $e_2$ as well takes it to $123$, just as if we had contracted both edges at once. In general the two iterated sums run over the same nested pairs of edge sets and give the same quotient with the same mark. This proves the coaction identity. The empty selection gives the counit identity.

For rooted trees the substitution coaction of Calaque, Ebrahimi-Fard and Manchon~\cite[Sec.~9.2]{CEM} likewise carries the root to its image. Here we may mark any vertex, irrespective of the edge orientations.

For linear functionals $F$ on $M$ and $\alpha$ on $C$, the dual action is
\begin{equation}\label{eq:action}
\begin{aligned}
 (F\act\alpha)(G,v)&:=(F\otimes\alpha)\rho(G,v)\\
 &=\sum_{S\subseteq E(G)}F(G/S,[v]_S)\alpha(G_S).
\end{aligned}
\end{equation}
By coassociativity, $(F\act\alpha)\act\beta=F\act(\alpha*\beta)$.

A character $\alpha$ of $C$ is a linear functional with $\alpha(\varnothing)=1$ and $\alpha(G_1\sqcup G_2)=\alpha(G_1)\alpha(G_2)$. We call $\alpha$ normalized if $\alpha(\bullet)=1$. Reference~\cite{Hopf} localizes $C$ at the group-like element $\bullet$. For normalized characters it suffices to take the quotient $\mathcal H=C/(\bullet-1)\cong C[\bullet^{-1}]/(\bullet-1)$. Since $(\bullet-1)$ is a biideal, $\mathcal H$ is a connected bialgebra graded by edge count and hence a Hopf algebra. Every normalized character factors through $\pi:C\to\mathcal H$, so the action in Eq.~\eqref{eq:action} is unchanged when we use the induced coaction
\begin{equation}\label{eq:hopfquotient}
 \rho_{\mathcal H}=(\mathrm{id}_M\otimes\pi)\rho .
\end{equation}
Notice that we project only the second factor. In particular, the marked vertex in the last row of Fig.~\ref{fig:coaction} survives. Normalized characters form a group under convolution. On $\mathcal H$ the inverse of $\alpha$ is $\alpha$ composed with the antipode.

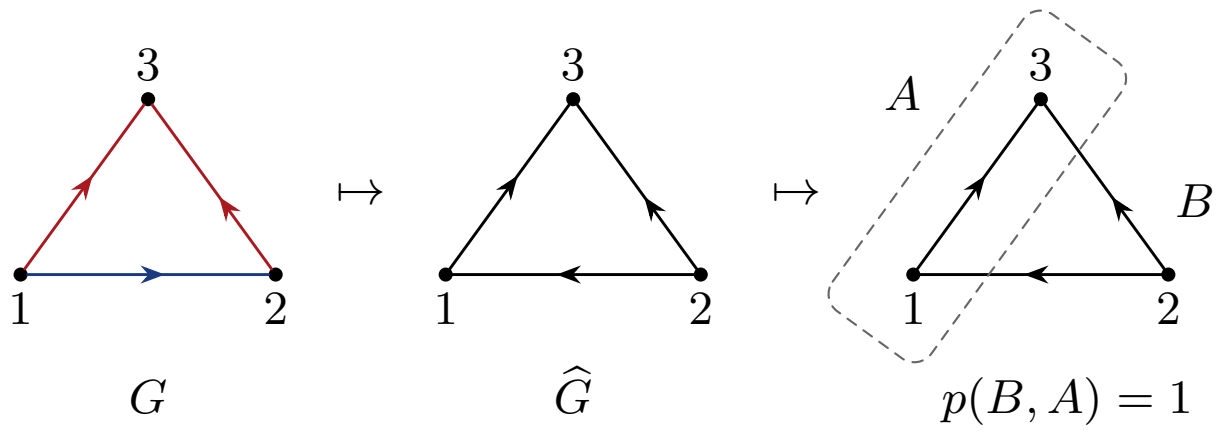
\begin{figure}[htbp]
\centering
\begin{tikzpicture}[qdiagram]
 \foreach \x/\n in {0/0,80/1,168/2}{
 \begin{scope}[xshift=\x pt]
 \vdotat{a}{7,0}\vdotat{b}{55,0}\vdotat{c}{31,33}
 \vat{a}{below=1pt}{1}\vat{b}{below=1pt}{2}\vat{c}{above=1pt}{3}
 \ifnum\n=0
   \blueedge{a}{b}\rededge{a}{c}\draw[redline=.44] (b)--(c);
   \node[anchor=base] at (31,-26) {$G$};
 \else
   \blackedge{b}{a}\blackedge{a}{c}\draw[blackline=.44] (b)--(c);
   \ifnum\n=1
    \node[anchor=base] at (31,-26) {$\widehat G$};
   \else
    \draw[region,rotate around={-36:(7,0)}] (-4.5,-14) rectangle (18.5,55);
    \node at (5,34) {$A$};\node at (60,14) {$B$};
    \node[anchor=base] at (36,-26) {$p(B,A)=1$};
   \fi
 \fi
 \end{scope}}
 \node at (71,15) {$\mapsto$};\node at (153,15) {$\mapsto$};
\end{tikzpicture}
\caption{\label{fig:wickorder}Reversing the blue arrow gives the operator order for the split $A=\{1,3\}$ and $B=\{2\}$.}
\end{figure}

To take a commutator we need the order of multiplication. Let $A$ and $B$ be the vertex sets of the left and right factors. Reading from right to left, we set $p_G(B,A)=1$ if every crossing arrow of $\redg$ points from $B$ to $A$ and zero otherwise. We write $p(B,A)$ when $G$ is understood. If no line crosses, $p(B,A)=p(A,B)=1$. The Wick product of the coefficients is then
\begin{equation}\label{eq:wick}
 (f\wk g)(G)=\sum_{A\sqcup B=V(G)}p_G(B,A)\,f(G|_A)g(G|_B).
\end{equation}
In Fig.~\ref{fig:wickorder} we take $A=\{1,3\}$ and $B=\{2\}$. The blue line $1\to2$ in $G$ becomes $2\to1$ in $\redg$. Both crossing arrows now point into $A$, so $p(B,A)=1$.

We take induced subgraphs and allow empty parts. The unit is the indicator of the empty graph. Associativity follows by summing over ordered three-part splits. For $f(\varnothing)=1$ the geometric series for the two-sided inverse $f\linv$ terminates on each graph. Thus $\diamond$ multiplies normal symbols at labeled slots and $*$ substitutes connected blocks.

To take the difference in Eq.~\eqref{eq:glz} on each graph, we assign an exterior generator $\theta_v$ to each vertex $v$. A mark selects the slot for the source insertion. We antisymmetrize the marks while keeping the operators bosonic. A $j$-form is homogeneous of degree $j$ in the generators. For forms we use the wedge product in Eq.~\eqref{eq:wick} and set
\begin{equation}\label{eq:d}
 \eta_G=\sum_{v\in\V}\theta_v,\qquad
 q_S^*\theta_{[w]_S}=\sum_{v\in[w]_S}\theta_v,\qquad
 (\dd f)(G)=\eta_G\wedge f(G).
\end{equation}
A mark on $[w]_S$ can come from any vertex in $[w]_S$.\footnote{With a factor $e^{x_v}$ per slot, $x_{[w]_S}=\sum_{v\in[w]_S}x_v$ and $q_S^*(\dd x_{[w]_S})=\sum_{v\in[w]_S}\dd x_v$. Replace $\theta_v$ by $\dd x_v$ and multiply a constant form by $\prod_v e^{x_v}$. Then $\dd$ in Eq.~\eqref{eq:d} acts as the exterior derivative. For an additive source we take the coefficient of $J$ before setting $J=0$.} We extend $q_S^*$ multiplicatively and set
\begin{equation}\label{eq:transport}
 (\T_\alpha f)(G)=\sum_S q_S^* f(G/S)\,\alpha(G_S),\qquad
 (\N f)(G)=(-1)^{|\V|}f(G).
\end{equation}
For a one-form $f(G)=\sum_v f(G;v)\theta_v$ we recover $\T_\alpha f=f\act\alpha$. The coefficient of $\theta_a\wedge\theta_b$ in $\dd f$ is $f(G;b)-f(G;a)$. If $[a]_S=[b]_S$, the same term in Eq.~\eqref{eq:action} contributes to both marks and drops out of the difference. In Fig.~\ref{fig:coaction} we could have marked $1$ or $3$ in place of $2$ without changing the last row. Thus the full contraction of a connected graph drops out before we know its weight (Sec.~\ref{ss:response}). For two marks we have
\begin{equation}\label{eq:rho-two}
 \rho_2(G,a\wedge b)=
 \sum_{S:\,[a]_S\ne[b]_S}\!\!(G/S,[a]_S\wedge[b]_S)\otimes G_S .
\end{equation}
Once two marks have merged, no further contraction can separate them. The coaction thus descends to the quotient by coincident marks.

\begin{lemma}[Compatibility]\label{lem:compat}
$\dd$ is a square-zero graded derivation of $\diamond$. For every character $\alpha$ the operators $\T_\alpha$ and $\N$ are unital algebra maps for $\diamond$ and commute with $\dd$.
\end{lemma}
\begin{demonstration}
The derivation property follows from $\eta_G=\eta_A+\eta_B$ for every split, and $\eta_G\wedge\eta_G=0$. Since $q_S^*\eta_{G/S}=\eta_G$, marking commutes with $\T_\alpha$. A split of $G/S$ lifts to a split of $G$ with no edge of $S$ crossing. Conversely one may first split $G$ and then choose two internal edge subsets independently. The crossing constraints are the same on both sides. Pullback respects the wedge, and $\alpha$ factors across the two extracted subgraphs. This proves the assertion for $\T_\alpha$. Vertex counts add under splits, which proves it for $\N$.
\end{demonstration}

For unmarked graphs, the compatibility of splitting and contraction is part of the Hopf description of the Magnusian~\cite{Hopf}. For a related result on finite topologies see Ref.~\cite{FFM}, Theorem~12. In the terminology of Ref.~\cite{Foissy}, Def.~2.3 and Prop.~2.4, $p(B,A)=1$ means that $A$ is an ideal of $\redg$. On simple directed graphs the scalar version of Eq.~\eqref{eq:wick} is dual to the vertex coproduct with the factors exchanged. We retain edge labels and colors. Proposition~2.6 of Ref.~\cite{Foissy} contracts connected vertex blocks. We sum over edge sets in Eq.~\eqref{eq:delta}, including those that leave tadpoles, and carry the marks through the contraction by Eq.~\eqref{eq:d}.

\subsection{The marked response}\label{ss:response}
Consider the red chain $1\to2\to3$. If we move the observable from $3$ to $2$, the interaction at $3$ takes place after the measurement and hence drops out of Eq.~\eqref{eq:source}. In Eq.~\eqref{eq:dexp} we use the same Magnusian in either case. We next show how moving the mark changes the coefficient from one to zero.

Each term in Eq.~\eqref{eq:dexp} contains one varied Magnus factor and $r$ unvaried ones. On a graph $G$, let $S$ consist of the lines internal to these factors. Contracting them leaves a graph $P=G/S$ with $m=r+1$ vertices. The varied factor becomes the marked vertex $[v]_S$. In particular, a line incident on $v$ may belong to $S$.

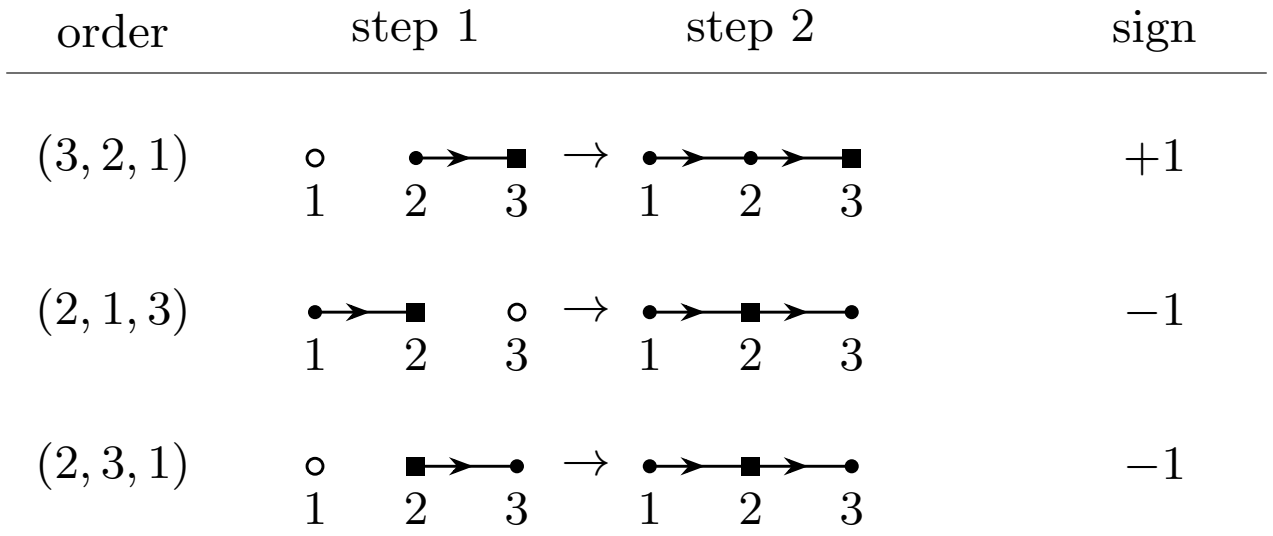
\begin{figure}[htbp]
\centering
\begin{tikzpicture}[qdiagram]
\node at (7,0) {order};\node at (64,0) {step 1};\node at (127,0) {step 2};\node at (203,0) {sign};
\draw[ruleline] (-13,-8)--(224,-8);
\foreach \y/\a/\b/\c/\sgn in {-24/3/2/1/+1,-53/2/1/3/-1,-82/2/3/1/-1}{
 \begin{scope}[yshift=\y pt]
 \node at (7,0) {$(\a,\b,\c)$};
 \foreach \j/\dx in {1/45,2/108}{
 \begin{scope}[xshift=\dx pt]
 \foreach \v in {1,2,3}{
 \ifnum\v=\a
  \vmarkat{v\v}{19*\v-19,0}
 \else
  \ifnum\v=\c
    \ifnum\j=1\node[opv] (v\v) at (19*\v-19,0) {};\else\vdotat{v\v}{19*\v-19,0}\fi
  \else\vdotat{v\v}{19*\v-19,0}\fi
 \fi
 \node at (19*\v-19,-8) {$\v$};}
 \ifnum\j=2\blackedge{v1}{v2}\blackedge{v2}{v3}
 \else\ifnum\c=1\blackedge{v2}{v3}\else\blackedge{v1}{v2}\fi\fi
 \end{scope}}
 \node at (203,0) {$\sgn$};
 \node at (96,0) {$\to$};
 \end{scope}}
\end{tikzpicture}
\caption{\label{fig:growth}Growth orders on the red chain, drawn in black. The square marks the initial vertex. An open vertex has yet to be added.}
\end{figure}

Starting at the mark in $P$, we add one vertex per commutator. In $\widehat P$ all lines joining the new vertex to the old block must point either towards the block or away from it. We assign $+1$ in the first case and $-1$ in the second. A mixed or empty set gives zero, and so does any tadpole in $P$. Following Ref.~\cite{Hopf}, Defs.~11.3, 11.5 and 11.6, we multiply the signs along each growth order and sum over all orders starting at $v$ to obtain $s(P;v)$. We set $s(\bullet;v)=1$. In Fig.~\ref{fig:growth} we have one order of sign $+1$ starting at $3$ and two of sign $-1$ starting at $2$.

Let $X$ be one on the edgeless singleton and zero elsewhere. With $Z=\ex(-X)$ we have $Z\linv=\ex(X)$.
\begin{lemma}[Signed spider]\label{lem:spider}
The one-form with coefficient $\Sp(P;v)=(-1)^m s(P;v)/m!$ satisfies
\begin{equation}\label{eq:spider}
 \Sp=Z\linv\wk\dd Z
 =-\sum_{r\ge0}\frac{\ad_{X,\diamond}^{\,r}(\dd X)}{(r+1)!}.
\end{equation}
Here $\ad_{X,\diamond}f=X\wk f-f\wk X$.
\end{lemma}
\begin{demonstration}
Differentiating $Z$ gives the series. In each commutator a vertex pointing towards the old block goes on the right and acquires a minus sign. One pointing away goes on the left. If no line joins the two, the placements cancel. Each step thus gives the negative of its growth sign. Together with the leading minus this gives $(-1)^m$.
\end{demonstration}

Let $\alpha$ be a normalized character and $n=|V(G)|$. Weighting each extraction $G_S$ by $\alpha(G_S)$, we define
\begin{equation}\label{eq:H}
 H_\alpha(G;v)=(-1)^n\sum_{S\subseteq\E}
                 \Sp(G/S;[v]_S)\alpha(G_S).
\end{equation}
For the chain in Fig.~\ref{fig:growth} we have
\begin{equation}
 \Sp(P;3)=-\tfrac16,\qquad \Sp(P;2)=\tfrac13 .
\end{equation}
With the overall sign in Eq.~\eqref{eq:H} these give the first terms in Fig.~\ref{fig:marked}(a) and (b). Notice that moving the mark from 3 to 2 changes only the first two terms. In the last two, 2 and 3 have already merged, just as in Fig.~\ref{fig:coaction}. The sum changes from one to zero.
\begin{figure}[htbp]
\centering
\begin{tikzpicture}[qdiagram]
\node at (16,13) {$S$};
\foreach \x/\lab in {56/{\varnothing},102/{\{e_1\}},148/{\{e_2\}},194/E}{
  \node at (\x,13) {$\lab$};}
\draw[ruleline] (-26,5)--(213,5);
\foreach \y/\caseid/\panel/\markid/\w/\cA/\cB/\cC/\cD/\tot in {
 0/0/a/3/{1/3}/{1/6}/{1/4}/{1/4}/{1/3}/1,
 -76/1/b/2/{1/3}/{-1/3}/{-1/4}/{1/4}/{1/3}/0,
 -152/2/c/3/{1/6}/{-1/6}/{1/4}/{-1/4}/{1/6}/0}{
 \begin{scope}[yshift=\y pt]
 \node at (-17,-13) {(\panel)};
 \node at (16,-13) {$G/S$};
 \vdotat{i}{39,-13}
 \ifnum\caseid=1
   \vmarkat{j}{56,-13}\vdotat{k}{73,-13}
   \vmarkat{p}{91,-13}\vdotat{q}{113,-13}
 \else
   \vdotat{j}{56,-13}\vmarkat{k}{73,-13}
   \vdotat{p}{91,-13}\vmarkat{q}{113,-13}
 \fi
 \vdotat{r}{137,-13}\vmarkat{s}{159,-13}
 \ifnum\caseid=2
   \rededge{j}{i}\rededge{s}{r}
 \else
   \rededge{i}{j}\rededge{r}{s}
 \fi
 \rededge{j}{k}\rededge{p}{q}\vmarkat{t}{194,-13}
 \foreach \v/\id in {i/1,j/2,k/3}{\vat{\v}{below=1pt}{\id}}
 \node at (16,-34) {$\omega(G_S)$};
 \node at (56,-34) {$1$};
 \node at (102,-34) {$-1/2$};\node at (148,-34) {$-1/2$};
 \node at (194,-34) {$\w$};
 \node at (16,-48) {term};
 \node at (56,-48) {$\cA$};\node at (102,-48) {$\cB$};
 \node at (148,-48) {$\cC$};\node at (194,-48) {$\cD$};
 \node at (125,-62) {$H_\omega(G;\markid)=\tot$};
 \ifnum\caseid<2 \draw[ruleline] (-26,-71)--(213,-71);\fi
 \end{scope}}
\end{tikzpicture}
\caption{\label{fig:marked}The four terms in Eq.~\eqref{eq:H} for $\alpha=\omega$. We label the edges $e_1,e_2$ from left to right.}
\end{figure}

To see how Eq.~\eqref{eq:H} follows from the operator expansion, recall that a connected Magnus factor carries a minus sign for every vertex but one. Together with the coefficient in Eq.~\eqref{eq:dexp} and one more sign per commutator relative to the growth signs, we find
\begin{equation}
 (-1)^{n-m}\,\frac{(-1)^{m-1}}{m!}\,(-1)^{m-1}\,s(G/S;[v]_S)
 =\frac{(-1)^{n+m}}{m!}\,s(G/S;[v]_S) .
\end{equation}

We can now repeat the logarithmic differentiation of Eq.~\eqref{eq:source} for each graph. We work with $\UU_\alpha=\N\T_\alpha Z$, whose Wick logarithm is $-\N\T_\alpha X$. Only the full contraction of a connected graph leaves a single vertex without edges, so the logarithm has coefficient $(-1)^{n+1}\alpha(G)$ on connected graphs and vanishes otherwise. By Lemma~\ref{lem:compat},
\begin{equation}\label{eq:MC}
 H_\alpha=\N\T_\alpha\Sp=\UU_\alpha\linv\wk\dd\UU_\alpha,\qquad
 \dd H_\alpha+H_\alpha\wk H_\alpha=0 .
\end{equation}
Thus the Maurer--Cartan equation holds for \emph{any} normalized character. It comes with the definition, whatever weights we take.

What does it say on a single graph? Moving the mark from $b$ to $a$ does not change the terms of Eq.~\eqref{eq:H} in which the two have merged. On a connected graph the full contraction contributes the weight of the graph, up to a sign, at every mark and so cancels in the difference. Taking the coefficient of $\theta_a\wedge\theta_b$ in Eq.~\eqref{eq:MC}, we find
\begin{equation}\label{eq:flat}
\begin{aligned}
 H_\alpha(G;a)-H_\alpha(G;b)
 &=\sum_{\substack{A\sqcup B=V(G)\\a\in A,\ b\in B}}
 \epsilon_G(A,B)H_\alpha(\Gr;a)H_\alpha(\Gb;b),\\
 \epsilon_G(A,B)&=p(B,A)-p(A,B).
\end{aligned}
\end{equation}
For instance, on a single red line from vertex 1 to vertex 2 we have
\begin{equation}\label{eq:redline}
 H_\alpha(G;1)=-\tfrac12-\alpha(G),\qquad
 H_\alpha(G;2)=\tfrac12-\alpha(G),\qquad
 \omega(G)=-\tfrac12 .
\end{equation}
The second exceeds the first by one for any weight. Setting the first to zero gives the last.

Conversely, any one-form that satisfies Eq.~\eqref{eq:flat} and shares the basic properties of a response comes from a set of weights. Once we know the smaller graphs and the response at one mark, Eq.~\eqref{eq:flat} gives us the responses at all the others.

\begin{prop}[Weights and responses]\label{prop:biject}
On colored time graphs, or on all formal colored quivers, Eq.~\eqref{eq:H} gives a bijection between normalized multiplicative weights and relabeling-invariant one-forms $H$ that take the value one on the edgeless singleton, vanish on disconnected graphs and satisfy Eq.~\eqref{eq:flat}. In either case the quotients $G/S$ may be formal.
\end{prop}
\begin{demonstration}
For normalized $\alpha$, Eq.~\eqref{eq:H} gives $H_\alpha(\bullet)=1$ and Eq.~\eqref{eq:MC} gives Eq.~\eqref{eq:flat}. On a disconnected graph $H_\alpha$ vanishes since contraction preserves the components and a growth order cannot reach a second component. Conversely, fix a connected graph $G$ with $n=|\V|$ vertices and at least one edge. Choose any vertex $v$. For $S=\E$ the quotient is a single vertex with spider value $-1$. Solving Eq.~\eqref{eq:H} for $\alpha(G)$ gives
\begin{equation}\label{eq:rec}
 \alpha(G)=\sum_{S\subsetneq\E}\Sp(G/S;[v]_S)\alpha(G_S)
            +(-1)^{n+1}H(G;v).
\end{equation}
Each $G_S$ on the right has fewer edges. Starting with $\alpha(\bullet)=1$, we can thus define $\alpha$ by induction on the number of edges and extend it by multiplicativity. By construction $H_\alpha(G;v)=H(G;v)$. Every split separating $v$ from another mark cuts at least one line. By induction the right-hand side of Eq.~\eqref{eq:flat} is therefore the same for $H_\alpha$ and $H$. They agree at every mark. Hence $\alpha(G)$ is independent of $v$, invariant under relabeling and unique.
\end{demonstration}

So far the weights can be anything. To single out the Magnus weights we need causality.

\section{Magnus weights and causal support}\label{sec:zeros}

Causality gives us zeros. We first use them to find the weights, and then we ask which responses are left.

\subsection{Reconstruction of Magnus weights}\label{sec:two}

An interaction later than the observable drops out of Eq.~\eqref{eq:source}. This is a statement about the sum of all graphs, but it holds for each of them. To see this, we give every line $e$ of $G$ its own oscillator. For a red line we put $a_e$ at the later end and $a_e^\dagger$ at the earlier one, and for a blue line the other way around. Let $V_v$ be the product of these operators at $v$. In the vacuum response of $V_v$ to first order in each of the other $V_u$, every line must be contracted, so only $G$ survives. By linearity the $V_u$ need not be hermitian. A line out of $v$ ends at a later interaction, which drops out. For the Magnus weights $\omega$ we thus have
\begin{equation}\label{eq:czero}
 H_\omega(G;v)=0\qquad\text{if a line leaves }v .
\end{equation}

In Fig.~\ref{fig:causal} we could have used any one of the three zeros to find the weight of $D$. How far can we go without using any of them? Only smaller graphs enter the right side of Eq.~\eqref{eq:flat}. Once we know the weights on graphs with fewer edges, this fixes all the differences between the responses. One zero then determines the weight. The same reasoning applies at any loop order. This leaves no room for any other weights.

\begin{theorem}[Reconstruction]\label{thm:rec}
Let $\alpha$ be normalized multiplicative weights on time graphs. The following are equivalent.
\begin{enumerate}
\renewcommand{\labelenumi}{(\roman{enumi})}
\setlength{\itemsep}{0pt}
\item The weights $\alpha$ are the Magnus weights $\omega$.
\item On each connected time graph the response $H_\alpha$ vanishes at every vertex with an outgoing line.
\item On each connected time graph with an edge it vanishes at one vertex with an outgoing line.
\end{enumerate}
\end{theorem}
\begin{demonstration}
Equation~\eqref{eq:czero} takes us from the first statement to the second, and the third asks for less. Suppose now that $\alpha$ has one zero on each graph and yet differs from $\omega$. Of all the connected graphs on which they differ, let $G$ be one with the fewest edges. It has at least one edge, since both weights are one on a single vertex. In Eq.~\eqref{eq:H} the weight of $G$ itself enters only through the full extraction $S=\E$, where the quotient is a single vertex with spider value $-1$. All other terms contain weights of smaller graphs, and there the two agree. With $n=|\V|$ we are left with
\begin{equation}\label{eq:unique}
 H_\alpha(G;v)-H_\omega(G;v)
 =(-1)^{n+1}\big[\alpha(G)-\omega(G)\big].
\end{equation}
At some vertex with an outgoing line the first response vanishes by assumption, and by Eq.~\eqref{eq:czero} so does the second. The two weights are then the same after all.
\end{demonstration}

We impose one zero on each graph, and the others follow on their own. Graphs with directed cycles have no time order, and causality leaves their weights open. On a time graph we can also solve for the weight. Setting the last term of Eq.~\eqref{eq:rec} to zero, we find it from those of the smaller graphs.

In Ref.~\cite{Diagrammar}, we used the vanishing weight of one coloring of a loop graph to find the weights of the others. Here we keep the coloring fixed and use the vanishing response to find the weight of the very same graph. At distinct points the same causal condition fixes the retarded products~\cite{DF}. Here it fixes the Magnus weights graph by graph.

\subsection{Causal support}\label{sec:causality}\label{ss:peel}

\begin{figure}[htbp]
\centering
\begin{tikzpicture}[qdiagram]
 \foreach \x/\j in {0/0,162/1,324/2}{
 \begin{scope}[xshift=\x pt]
  \vdotat{n1}{0,0}\vdotat{n2}{25,14}\vdotat{n3}{25,-14}\vmarkat{n4}{50,0}
  \ifcase\j \rededge{n1}{n2}\rededge{n1}{n3}\or
   \blueedge{n1}{n2}\blueedge{n1}{n3}\or
   \blueedge{n1}{n2}\rededge{n1}{n3}\fi
  \rededge{n2}{n4}\rededge{n3}{n4}
  \vat{n1}{left=1pt}{1}\vat{n2}{above=1pt}{2}\vat{n3}{below=1pt}{3}\vat{n4}{right=1pt}{4}
  \node at (68,0) {$=$};
  \ifnum\j=2 \node at (79,0) {$0$};
  \else
   \node at (80,0) {$\ifnum\j=0 +\else-\fi$};
   \vdotat{m2}{92,14}\vdotat{m3}{92,-14}\vmarkat{m4}{117,0}
   \rededge{m2}{m4}\rededge{m3}{m4}
   \vat{m2}{above=1pt}{2}\vat{m3}{below=1pt}{3}\vat{m4}{right=1pt}{4}
  \fi
 \end{scope}}
\end{tikzpicture}
\caption{\label{fig:peel}Removing the earliest interaction from the response at 4. Only its own lines matter.}
\end{figure}
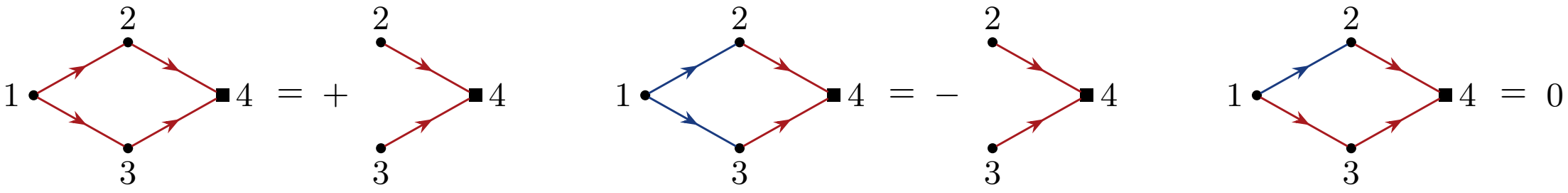

We know the weights from the zeros. We now go on to the responses that are not zero. Let $b$ be the earliest vertex of a connected time graph and let $v$ be any other vertex. We compare the two marks in Eq.~\eqref{eq:flat} and look at the part $B$ that contains $b$. If a line leaves $b$ inside $B$, the response at $b$ vanishes by causality. If no line does and $B$ contains another vertex, then $b$ is cut off from it and the response vanishes as well. We are left with a single split, the one that removes $b$ alone. Since the response of $G$ itself also vanishes at $b$, we find
\begin{equation}\label{eq:peel}
 H_\omega(G;v)=\epsilon_b\,H_\omega(G\setminus b;v),\qquad
 \epsilon_b=
 \begin{cases}
 +1&\text{if all lines leaving $b$ are red},\\
 -1&\text{if all lines leaving $b$ are blue},\\
 \hphantom{+}0&\text{if the colors are mixed}.
 \end{cases}
\end{equation}
The weights no longer appear. Reading Eq.~\eqref{eq:source} as a nested commutator, we have simply undone the outermost one (Fig.~\ref{fig:peel}).

We repeat this step until only the observable is left. The response vanishes if the graph falls apart on the way, or if the observable becomes the earliest of several vertices, since a line then leaves it. This happens precisely when another vertex is a sink. The response thus survives only if the observable is the unique sink and all lines leaving each interaction have the same color. It is then plus or minus one, with a minus sign for every blue shot.

For the graph $D$ in Fig.~\ref{fig:causal} we can take the first step even before we know its weight. Only proper subgraphs enter the right side of Eq.~\eqref{eq:flat}, and removing vertex 1 gives the difference of one in Eq.~\eqref{eq:Dresp}.

We can count the zeros that causality did not ask for. We take a connected graph with $E$ lines and $L$ loops and let the observable be its only sink. Of the $2^E$ colorings we keep those with a single color for each shot. Since there are $E-L$ interactions, we find
\begin{equation}\label{eq:count}
 \#\{\text{colorings with }H_\omega\ne0\}=2^{E-L} .
\end{equation}
On a tree we keep every coloring. Each loop leaves only half of them.

In the black--cut basis we can tell these zeros from the causal ones. If no black line leaves an interaction, it cannot reach the observable along black lines. If an even number leaves it, it may well reach the observable, and by Eq.~\eqref{eq:shot} the response still vanishes. An interaction can thus lead to the observable and still leave it alone. Only odd numbers survive, which leaves $2^L$ choices of the black lines.

For the Magnus weights and a non-sink $b$, the left side of Eq.~\eqref{eq:flat} reduces to the response at $a$. If the two marks lie on the same undirected cycle, each split cuts at least two lines. In a nonzero term both parts are connected, so every line we cut after the first takes away one loop. At one loop we are thus left with two trees.

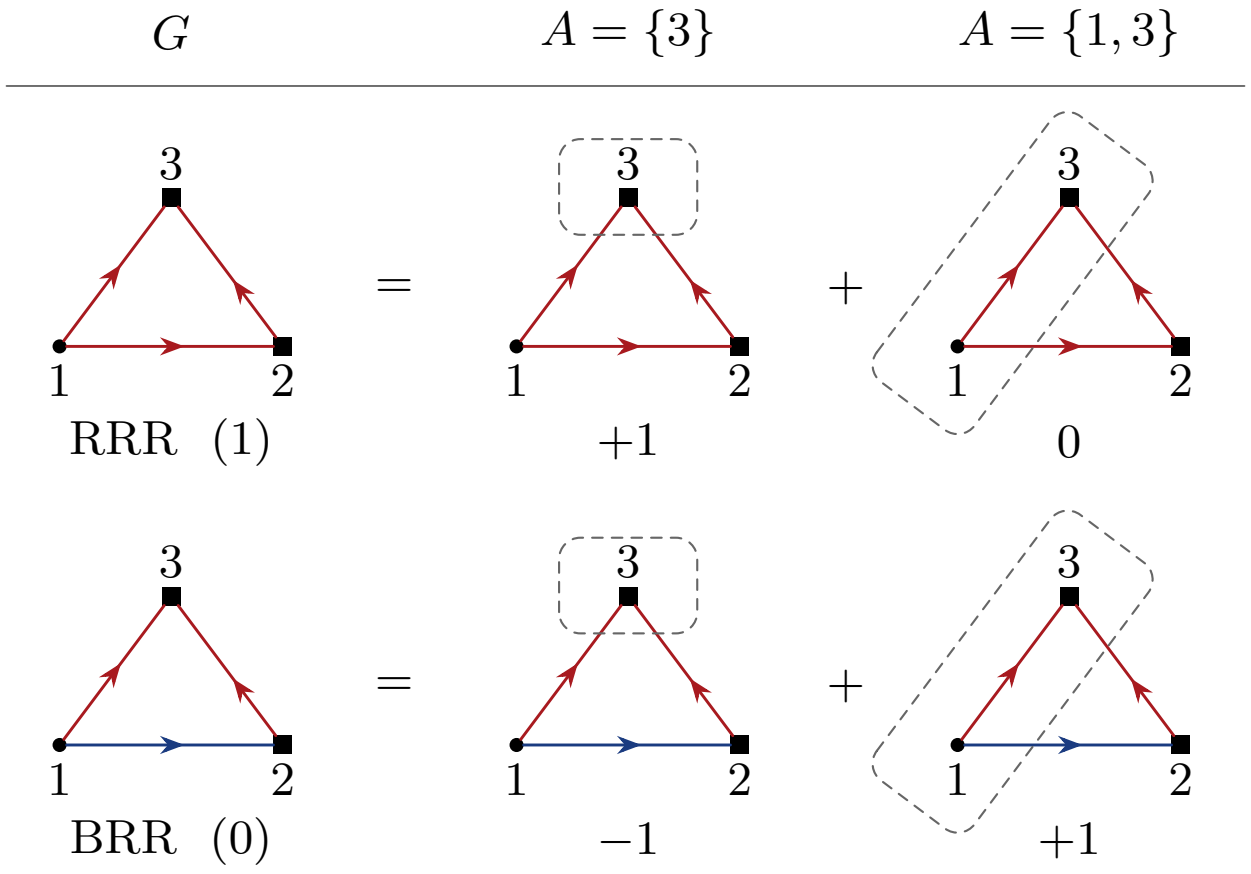
\begin{figure}[htbp]
\centering
\begin{tikzpicture}[qdiagram]
\node at (28,16) {$G$};
\node at (114,16) {$A=\{3\}$};
\node at (197,16) {$A=\{1,3\}$};
\draw[ruleline] (-3,6)--(230,6);
\foreach \y/\flag/\name/\tot/\first/\second in {
 -6/0/RRR/1/{+1}/0,-81/1/BRR/0/{-1}/{+1}}{
 \begin{scope}[yshift=\y pt]
 \foreach \x/\j in {28/0,114/1,197/2}{
  \begin{scope}[xshift=\x pt]
  \vdotat{i}{-21,-37}\vmarkat{j}{21,-37}\vmarkat{k}{0,-9}
  \ifnum\flag=0 \rededge{i}{j}\else\blueedge{i}{j}\fi
  \rededge{i}{k}\draw[redline=.44] (j)--(k);
  \vat{i}{below=1pt}{1}\vat{j}{below=1pt}{2}\vat{k}{above=1pt}{3}
  \ifnum\j=1
    \draw[region] (-13,-16) rectangle (13,2);
    \node at (0,-55) {$\first$};
  \else\ifnum\j=2
    \draw[region,rotate around={-36.87:(-21,-37)}] (-32.5,-51) rectangle (-9.5,11.5);
    \node at (0,-55) {$\second$};
  \else
    \node at (0,-55) {\name\ \ $(\tot)$};
  \fi\fi
  \end{scope}}
 \node at (70,-26) {$=$};\node at (155,-26) {$+$};
 \end{scope}}
\end{tikzpicture}
\caption{\label{fig:tri}The dashed outline encloses $A$. Arrows follow physical time. Parentheses give the sum.}
\end{figure}

In Fig.~\ref{fig:tri} we compare the responses at 3 and 2 and list the colors of the lines 12, 13 and 23 in this order. With all three lines red only the first split contributes. Making the line 12 blue changes the sign of the shot outside the dashed outline and allows the second split. Indeed, once we reverse the blue line, both 12 and 23 point into the second outline, as in Fig.~\ref{fig:wickorder}. The two terms cancel.

We can check the same cancellation directly in Eq.~\eqref{eq:H}. For each coloring just two extractions contribute to the difference,
\begin{equation}
\begin{aligned}
 \text{RRR},\ S=\varnothing,\{12\}:&\quad \tfrac12+\tfrac12=1,\\
 \text{BRR},\ S=\{13\},\{12\}:&\quad \tfrac12-\tfrac12=0 .
\end{aligned}
\end{equation}
In both cases the triangle weight drops out.

In the black--cut basis the commutator selects an odd number of black lines across the split. Here one crossing line is black and one symmetric. A black line from $A$ to $B$ in physical time gives an extra minus sign. Both trees are all black, as we shall see in Sec.~\ref{sec:example}. Equation~\eqref{eq:flat} factorizes the coefficient before integration. The crossing lines still carry the loop integral. For loop--tree relations between integrals see Ref.~\cite{CaronHuot}. In the cubic theory of Ref.~\cite{Brandhuber}, Sec.~7.2, the one-loop Magnus amplitude is a phase-space integral of the forward limit of a single tree amplitude with two additional legs and tadpoles removed.

\subsection{The unique-sink rule}\label{ss:sink}
In a product of observables we will have to keep track of the paths that remain when we delete lines. We therefore write the same rule as a sum over deletions, which also makes sense on formal graphs.

Compare Fig.~\ref{fig:marked}(a) and (c). We keep the mark at $3$ and reverse the line between $1$ and $2$. In (c), $1$ is still connected to $3$, but no directed path takes us from $1$ to $3$. Both are now sinks. For an uncolored directed graph $Q$ we set
\begin{equation}\label{eq:R}
 R(Q,v)=\ind_{\{Q\ {\rm acyclic},\ \sink(Q)=\{v\}\}} .
\end{equation}
Let $\eb$ and $\er$ be the sets of blue and red lines of $G$. For $T\subseteq\eb$, let $G[T]$ retain all vertices, all red lines and just the blue lines in $T$, with the original directions and the colors dropped.
\begin{prop}[Causal root]\label{prop:root}
For any colored graph, with $\omega$ as in Eq.~\eqref{eq:inputs},
\begin{equation}\label{eq:root}
 H_\omega(G;v)=\sum_{T\subseteq\eb}(-1)^{|T|}R(G[T],v).
\end{equation}
On a time graph the response vanishes unless $v$ is the unique sink and all lines leaving each interaction have the same color. In that case $H_\omega(G;v)=(-1)^{N_B}$, where $N_B$ counts the blue shots.
\end{prop}

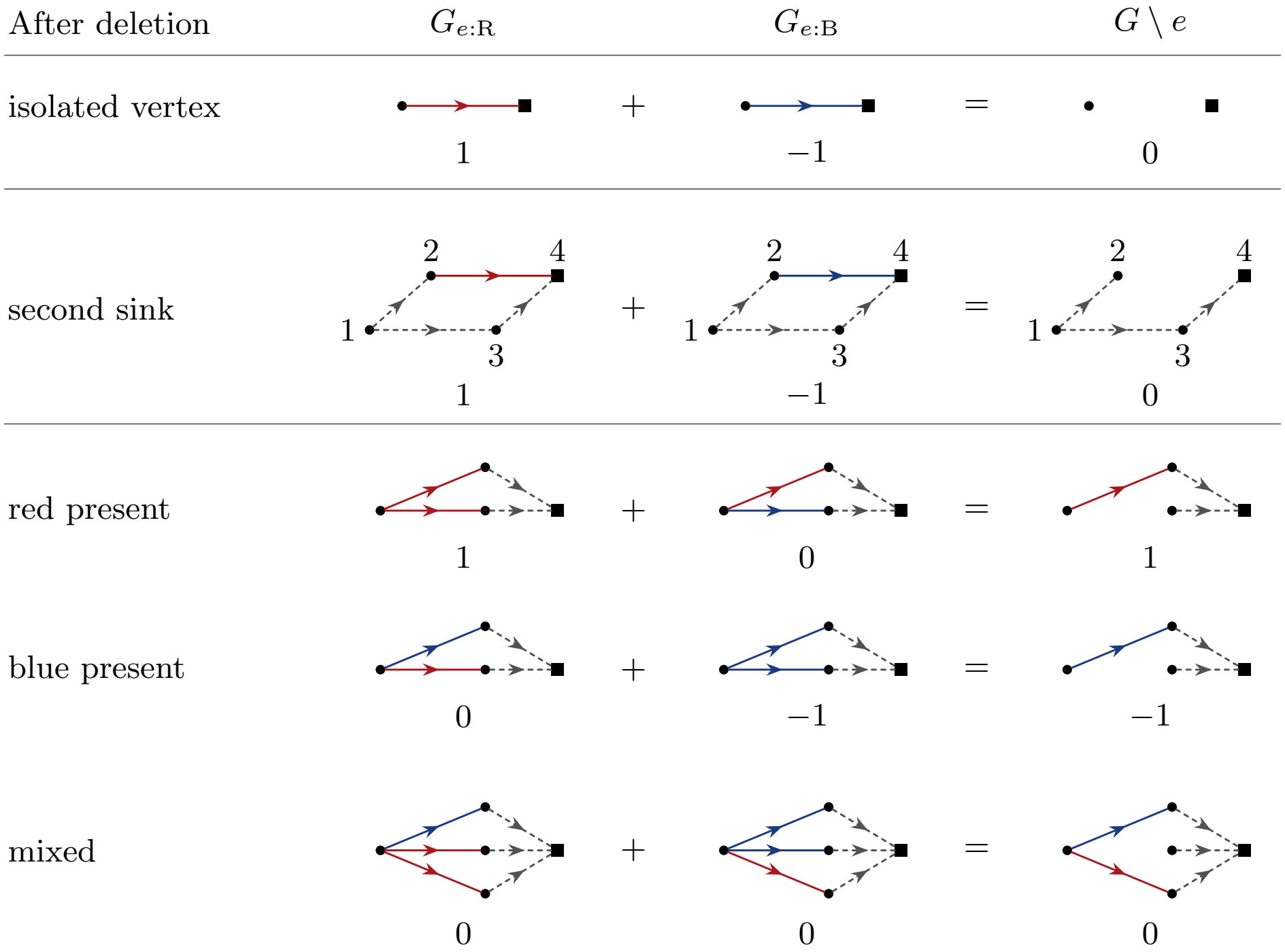
\begin{figure}[htbp]
\centering
\begin{tikzpicture}[qdiagram,
 fixed/.style={draw=black!68,dash pattern=on 1.15pt off 1.5pt,midwayarrow}]
 \node[anchor=west] at (0,9) {After deletion};
 \node at (127,9) {$G_{e:{\rm R}}$};
 \node at (222,9) {$G_{e:{\rm B}}$};
 \node at (317,9) {$G\setminus e$};
 \draw[ruleline] (0,0)--(353,0);
 \foreach \y/\n/\name/\va/\vb/\vc in {
  -14/0/{isolated vertex}/1/-1/0,
  -61/1/{second sink}/1/-1/0,
  -126/2/{red present}/1/0/1,
  -170/3/{blue present}/0/-1/-1,
  -220/4/{mixed}/0/0/0}{
  \begin{scope}[yshift=\y pt]
  \ifnum\n=1
    \node[anchor=west] at (0,-9) {\name};
  \else
    \node[anchor=west] at (0,0) {\name};
  \fi
  \foreach \x/\col/\val in {127/0/\va,222/1/\vb,317/2/\vc}{
   \begin{scope}[xshift=\x pt]
   \ifnum\n=1
    \vdotat{s}{-9,0}\vmarkat{m}{26,0}
    \vdotat{a}{-26,-15}\vdotat{b}{9,-15}
    \draw[fixed] (a)--(s);\draw[fixed] (a)--(b);\draw[fixed] (b)--(m);
    \node at (-9,7) {$2$};\node at (26,7) {$4$};
    \node at (-32,-15) {$1$};\node at (9,-22) {$3$};
    \node at (0,-33) {$\val$};
   \else
    \ifnum\n=0
     \vdotat{s}{-17,0}\vmarkat{m}{17,0}
     \node at (0,-13) {$\val$};
    \else
     \vdotat{s}{-23,0}\vdotat{m}{6,0}\vmarkat{o}{26,0}
     \draw[fixed] (m)--(o);
     \vdotat{t}{6,12}\draw[fixed] (t)--(o);
     \ifnum\n=2 \rededge{s}{t}\else \blueedge{s}{t}\fi
     \ifnum\n=4
      \vdotat{z}{6,-12}\draw[fixed] (z)--(o);\rededge{s}{z}
      \node at (0,-23) {$\val$};
     \else
      \node at (0,-13) {$\val$};
     \fi
    \fi
   \fi
   \ifcase\col \rededge{s}{m}\or \blueedge{s}{m}\fi
   \end{scope}}
  \ifnum\n=1
    \node at (174,-9) {$+$};\node at (269,-9) {$=$};
  \else
    \node at (174,0) {$+$};\node at (269,0) {$=$};
  \fi
  \end{scope}}
 \draw[ruleline] (0,-37)--(353,-37) (0,-102)--(353,-102);
\end{tikzpicture}
\caption{\label{fig:color}The horizontal line $e$ is red, blue or absent. Dotted arrows denote fixed red lines.}
\end{figure}

Adding the red and blue versions of a line $e$ cancels all terms in Eq.~\eqref{eq:root} that retain $e$. This leaves the response on $G\setminus e$ (Fig.~\ref{fig:color}). Suppose $e$ is the only line leaving an interaction. Deleting it may disconnect the graph, as in the first row. In the second row we delete $2\to4$ from Fig.~\ref{fig:causal}. Vertex $2$ is still connected to $4$ through $1$ and $3$, but is now a sink as well. In either case the response vanishes.

We write $\LE(Q)$ for the linear extensions, the total orders of the vertices that respect every arrow. We use $e_0(Q)=|\LE(Q)|/|V(Q)|!$, which vanishes on directed cycles, including tadpoles, and set
\begin{equation}\label{eq:inputs}
\begin{aligned}
\ee(G)&=e_0(\redg),\qquad \bchar(G)=\allblue,\\
 \nu(G)&=(-1)^{|\eb|}e_0(G^\circ),\qquad \omega=\nu^{*-1}.
\end{aligned}
\end{equation}
We obtain $G^\circ$ by dropping blue tadpoles and forgetting colors, and $\omega$ by composing $\nu$ with the antipode of $\mathcal H$. In Ref.~\cite{Hopf}, $\nu=e_{\rm RB}$ and $\omega=\omega_{\rm RB}$. With the order of factors in Eq.~\eqref{eq:delta}, Proposition~8.4 and Theorem~8.5 there give
\begin{equation}\label{eq:unmarked}
 \ee=\bchar*\nu,\qquad \ee*\omega=\bchar .
\end{equation}
At fixed order, reversing a blue non-loop arrow replaces its constraint $c$ by $1-c$. Expanding selects the blue lines in $S$ in Eq.~\eqref{eq:delta} along with all red lines. A blue tadpole gives $1-1$. Averaging over orders gives the first identity and inversion gives the second.

\begin{demonstration}[Proof on time graphs]
We have already found the second part by removing the interactions one by one. It remains to do the sum in Eq.~\eqref{eq:root}. Any unmarked sink survives every deletion. An all-red shot gives $+1$. For $j>0$ blue lines alone we find $\sum_{k=1}^j(-1)^k\binom jk=-1$. With a red line present as well we include $k=0$ and obtain zero.

We can also reach the second part without any operators. Since $\ex(X)=\ee$ counts ordered singleton splits, Eq.~\eqref{eq:unmarked} gives $\UU_\omega\linv=\N\bchar$ on all formal graphs. Let $\sigma$ exchange the colors as in Eq.~\eqref{eq:rb} and $\rchar(G)=\bchar(\sigma G)=\ind_{\{\eb=\varnothing\}}$ (Ref.~\cite{Hopf}, Props.~8.1, 8.6 and Theorem~8.7). On time graphs,
\begin{equation}\label{eq:time-response}
 (\N\bchar)\wk\rchar=1_{\diamond},\qquad
 H_\omega=(\N\bchar)\wk\dd\rchar .
\end{equation}
The left factor allows only blue internal lines and the right only red ones. By Eq.~\eqref{eq:wick} a red line forces its tail to the right and a blue line to the left, ruling out mixed shots. Every nonempty time graph has a sink. Its two placements cancel, giving $\UU_\omega=\rchar$. The second identity follows by Eq.~\eqref{eq:MC}. Marking $v$ keeps it on the right. Any other sink still cancels. For a unique sink $v$ and single-color shots, the only remaining assignment gives one minus sign per blue shot.
\end{demonstration}

On a red tadpole $G$ we have $\UU_\omega(G)=0$ but $\rchar(G)=1$. For formal graphs we use the deletion map
\begin{equation}\label{eq:delete}
 (\Ds f)(G)=\sum_{T\subseteq\eb}(-1)^{|T|} f(G[T]).
\end{equation}
It commutes with $\dd$ and $\N$, sends $\eps$ to $\bchar$ and preserves Wick products. For a fixed split, a blue line crossing from right to left cancels between retention and deletion. One from left to right must be deleted. These are the reversed-blue constraints of Eq.~\eqref{eq:wick}. The internal sums factor. For a proof on formal graphs see Appendix~\ref{app:prop1}. With blue lines alone, the sum in Eq.~\eqref{eq:root} is known from network reliability~\cite{SatPrabhakar,SatHagstrom}. It gives one minus sign per unmarked vertex if each reaches $v$ along the arrows, and zero otherwise, with or without directed cycles.

Color exchange reverses the scalar Wick product but preserves powers. Taking Wick logarithms of $\rchar(G)=\bchar(\sigma G)$ and using $\log_\diamond\bchar=\T_\omega X$ gives, for connected time graphs,
\begin{equation}\label{eq:color-exchange}
 \omega(\sigma G)=(-1)^{|V(G)|+1}\omega(G).
\end{equation}
For example, a red arrow has weight minus one half and a blue one plus one half.

We can now compare what the Magnusian contains with what an observable sees. We keep the lines of a graph and drop the arrows. A time order then tells us which way each line points, and the arrows never close a cycle. Time orders with the same arrows give the same time graph, so we count the ways to draw the arrows. In the Magnusian we sum over all of them and over all colors, and in Table~\ref{tab:seen} we count the terms that survive.
\begin{table}[htbp]
\centering
\begin{tabular}{@{}lccccc@{}}
\toprule
 & \multicolumn{2}{c}{Arrows} & \multicolumn{3}{c}{Colored time graphs}\\
\cmidrule(lr){2-3}\cmidrule(l){4-6}
Graph & all & seen & all & $\omega\ne0$ & $H_\omega\ne0$\\
\midrule
Line & 2 & 1 & 4 & 4 & 2\\
Triangle & 6 & 2 & 48 & 36 & 8\\
Square & 14 & 3 & 224 & 172 & 24\\
\bottomrule
\end{tabular}
\caption{\label{tab:seen}What the Magnusian contains and what one observable sees.}
\end{table}

An observable sees only the graphs in which every vertex leads to it. On a tree there is just one way to draw the arrows, with every line pointing towards the observable~\cite[Lemma~4.1]{EpsteinTrees}. For each way that it sees, Eq.~\eqref{eq:count} gives the number of colorings that remain. The number of ways is the same wherever we put it~\cite{GZ}. On the square the Magnusian contains all fourteen ways. The observable sees only three.

\section{Ordered products of observables}\label{sec:words}

For a single observable we have found two rules. Every interaction must lead to the observable, and an odd number of black lines must leave every interaction, just as in the Schwinger--Keldysh formalism. We now ask what becomes of these rules in a correlator, a product of observables each at its own time. We call these observables the readouts. In Sec.~\ref{ss:runs} we extend reachability to any product and find one term for each run of later readouts. The odd rule holds for all graphs precisely when there is never more than one run (Sec.~\ref{ss:onefold}). With at most two runs the coefficient is still zero or a power of two up to a phase, at any loop order (Sec.~\ref{ss:tworuns}). With three runs this fails. For any number of runs we find the coefficient from the black paths between the readouts.

\subsection{Paths and runs}\label{ss:runs}

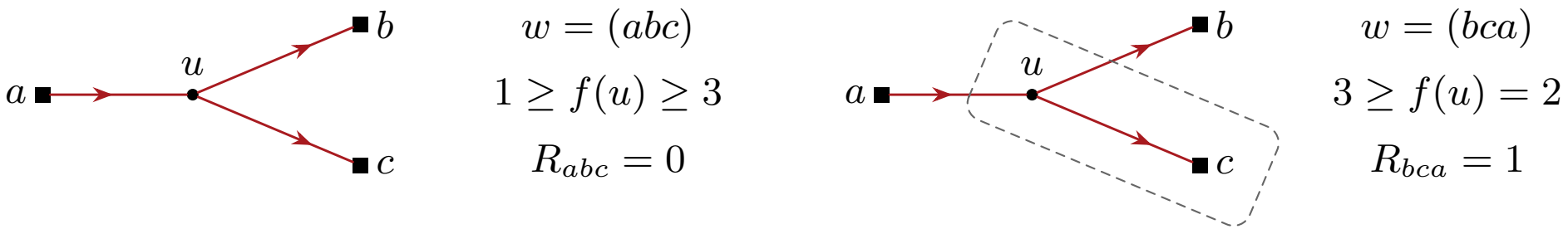
\begin{figure}[htbp]
\centering
\begin{tikzpicture}[qdiagram]
\foreach \x/\j/\order in {0/0/abc,190/1/bca}{
 \begin{scope}[xshift=\x pt]
 \vmarkat{a}{8,0}\vdotat{u}{42,0}\vmarkat{b}{80,16}\vmarkat{c}{80,-16}
 \draw[redline=.46] (a)--(u);\draw[redline=.74] (u)--(b);\draw[redline=.74] (u)--(c);
 \vat{a}{left=1pt}{a}\vat{u}{above=2pt}{u}
 \vat{b}{right=1pt}{b}\vat{c}{right=1pt}{c}
 \node at (136,15) {$w=(\order)$};
 \ifnum\j=0
  \node at (136,0) {$1\ge f(u)\ge3$};
  \node at (136,-15) {$R_{abc}=0$};
 \else
  \draw[region,rotate around={-22.83:(42,0)}] (29,-10) rectangle (98,14);
  \node at (136,0) {$3\ge f(u)=2$};
  \node at (136,-15) {$R_{bca}=1$};
 \fi
 \end{scope}}
\end{tikzpicture}
\caption{\label{fig:words}Since $a$ reaches both $b$ and $c$, it must come last. In $bca$, Eq.~\eqref{eq:max} places $u$ with $c$.}
\end{figure}

In Fig.~\ref{fig:words} the interaction $u$ reaches both $b$ and $c$. To decide where to place $u$, we need to know in which order we multiply the observables. We evolve each one up to its own time as in Eq.~\eqref{eq:source} and multiply the results from left to right in the order $w=(a_1,\ldots,a_k)$, irrespective of time order. Let $M=\{a_1,\ldots,a_k\}$ be the set of distinct marks, $N=|\V|-k$ the number of interactions and $W_w(G)$ the reduced red--blue coefficient before taking the expectation value.

For an uncolored time graph $Q$, set $R_w(Q)=1$ if every sink is marked and no directed path runs from $a_i$ to $a_j$ with $i<j$. Otherwise set $R_w(Q)=0$. The same ordering condition appears in the graphs of the interacting star product~\cite[Def.~6.18]{Hawkins}.

\begin{theorem}[Ordered coefficient]\label{thm:words}
For a labeled time graph $G$,
\begin{equation}\label{eq:word}
 W_w(G)=(\Ds R_w)(G)=
 \sum_{T\subseteq\eb}(-1)^{|T|}R_w(G[T]).
\end{equation}
\end{theorem}
\begin{demonstration}
Assign each vertex $x$ to a factor $f(x)$, with $f(a_j)=j$. By Eq.~\eqref{eq:wick},
\begin{equation}\label{eq:assignment}
 W_w(G)=\sum_f p_f\prod_{j=1}^k H_\omega(G|_{f^{-1}(j)};a_j),
 \qquad
 p_f=\prod_{x\to y\ \text{in }\redg}\ind_{\{f(x)\ge f(y)\}} .
\end{equation}
Suppose first that all lines are red. Along a path the label $f$ cannot increase, so $f(x)\ge j$ whenever $x$ reaches $a_j$. By Proposition~\ref{prop:root}, $x$ must also reach the mark of its own block. Hence, allowing paths of length zero,
\begin{equation}\label{eq:max}
 f(x)=\max\{j\mid x\rightsquigarrow a_j\}.
\end{equation}
Every sink must then be marked and no $a_i$ can reach $a_j$ for $i<j$. Conversely, the first condition ensures that the maximum exists and the second that $f(a_i)=i$. Along any arrow the set of reachable marks can only shrink. Thus $f$ stays constant along a path to the maximizing mark, and each block is rooted. The unique assignment contributes one.

Applying $\Ds$ to this red product gives Eq.~\eqref{eq:assignment}, since $\Ds$ preserves Wick products and sends each rooted factor to $H_\omega$ by Eqs.~\eqref{eq:delete} and~\eqref{eq:root}.
\end{demonstration}

Exchanging adjacent readouts can change $W_w$ only if a directed path joins them without passing through another readout. Only the relative order of the pair changes. In any $G[T]$ a path through a third readout would rule out both orders. For two readouts we recover $W_{ab}-W_{ba}=H_\omega(G;a)-H_\omega(G;b)$.

In Sec.~\ref{ss:peel} we removed the interactions from the earliest on. We now do the same for a product. By the Leibniz rule the commutator of an interaction $u$ with the product is a sum over the later factors. Each term is the difference of two insertions of $u$, one to the right of the factor and one to its left. Between two neighboring later factors the same insertion appears twice with opposite signs and cancels. Only the two ends of each group of neighbors remain.

At time $t$ we call position $j$ active if $t_{a_j}>t$. A \emph{run} is a maximal interval of active positions in the word. We number the runs at time $t_u$ from left to right and write $R_s$ and $B_s$ for the products of red and blue contractions from $u$ to run $s$. One term per run remains,
\begin{equation}\label{eq:runsum}
 \frac1\ii\sum_s R_1\cdots R_{s-1}\,(R_s-B_s)\,B_{s+1}B_{s+2}\cdots .
\end{equation}
The difference is the shot of Eq.~\eqref{eq:shot}. The lines to the other runs are ordinary contractions, red to the left and blue to the right.

Now let $K$ be the set of black lines in a graph with $N$ interactions, and let $m=|K|$. By Eq.~\eqref{eq:cutblack} each black line gives a factor of $\pm\ii/2$ and each difference a factor of two. We take these out and write
\begin{equation}\label{eq:scale}
 \WB_w(K)=(\ii/2)^{m-N} I_w(K).
\end{equation}
If $k_s$ counts the black lines from $u$ to run $s$, placing $u$ in run $s$ then gives
\begin{equation}\label{eq:run}
 \ind_{\{k_s\ {\rm odd}\}}\,(-1)^{\sum_{r>s} k_r}.
\end{equation}
The odd rule holds in the chosen run, and each black line to a run on the right gives a minus sign. A readout has no commutator of its own. We only count the signs of its black lines going to the right.

As we go back in time, runs can combine but never divide. A line that ends on $u$ thus sees only the run in which we have placed $u$. We can sum over the interactions from the latest to the earliest, keeping only the run of each. The integer $I_w(K)$ counts these placements with their signs.

\begin{figure}[!htbp]
\centering
\begin{tikzpicture}[
    x=26pt,y=17.2pt,font=\small,inner sep=1pt,outer sep=0pt,
    line cap=round,line join=round,line width=.65pt,
    readout/.style={rectangle,inner sep=0pt,minimum size=3.55pt,fill=black},
    level/.style={draw=black!50,line width=.36pt,dash pattern=on 1.8pt off 2.1pt},
    section/.style={draw=black,line width=2pt,line cap=butt}]
  \draw[->,line width=.43pt] (-.40,0)--(-.40,5.72) node[left=3pt] {$t$};
  \foreach \j in {0,...,5}
    \draw[line width=.43pt] (-.48,\j) node[left=1pt] {$\j$} --(-.32,\j);
  \foreach \panel/\u/\v/\n in {0/3/2/1,1/2/3/3}{
    \begin{scope}[xshift=\panel*194pt]
      \node at (6.24,4.33) {runs};
      \node[above] at (1,5.21) {$a$};
      \node[above] at (3,4.21) {$c$};
      \node[below] at (4,.78) {$d$};
      \foreach \h/\countatcut in {3.5/2,2.5/\n}{
        \draw[level] (-.14,\h)--(5.85,\h);
        \node at (6.24,\h) {$\countatcut$};}
      \draw (0,0)--(1,5)--(2,\u)--(3,4)--(4,1)--(5,\v)--(6,0);
      \foreach \x/\y in {1/5,2/\u,3/4,4/1,5/\v}
        \node[readout] at (\x,\y) {};
      \draw[section] (.7,3.5)--({1+1.5/(5-\u)},3.5)
                     ({3-.5/(4-\u)},3.5)--({3+.5/3},3.5);
      \ifnum\panel=0
        \draw[section] (.5,2.5)--(3.5,2.5);
        \node[right] at (2.24,2.94) {$e$};
        \node[right] at (5.23,2) {$b$};
        \node at (3,-.86) {(a)\quad $\tau(w)=3,\quad p(w)=2$};
      \else
        \draw[section] (.5,2.5)--({1+2.5/3},2.5)
                       (2.25,2.5)--(3.5,2.5)
                       (4.75,2.5)--({5+.5/3},2.5);
        \node[right] at (2.23,1.94) {$b$};
        \node[right] at (5.23,2.94) {$e$};
        \node at (3,-.86) {(b)\quad $\tau(w)=3,\quad p(w)=3$};
      \fi
    \end{scope}}
\end{tikzpicture}
\caption{\label{fig:runs}The thick segments show the runs. In (a) $e$ joins $a$ and $c$. In (b) it starts a third run.}
\end{figure}
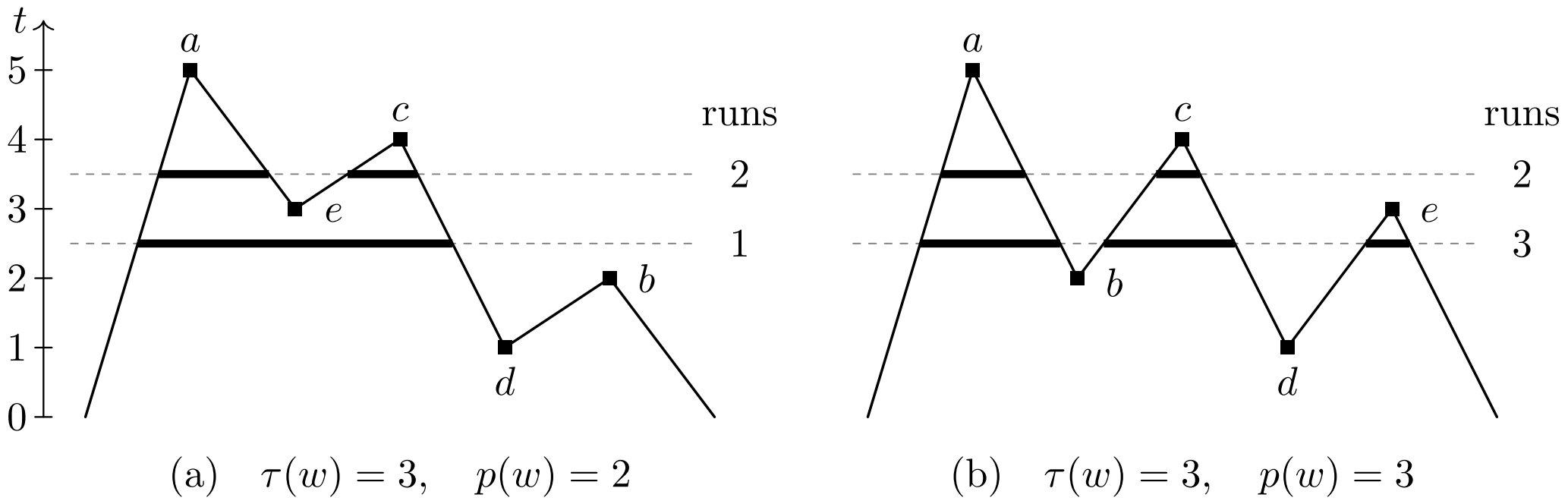

Let $p(w)$ be the largest number of runs at any one time. This is not the same as the number of timefolds. In Fig.~\ref{fig:runs} we keep all five times fixed and interchange $b$ and $e$. In either order the contour turns back three times in the future. We count one such turn at each local maximum, adjoining the initial time at both ends of the word~\cite[Sec.~5.1]{Haehl}. Let $\tau(w)$ be this number of timefolds.

\begin{prop}[Runs and timefolds]\label{prop:folds}
For distinct times $p(w)\le\tau(w)$, with equality for $\tau(w)\le2$. For every $\tau\ge2$ there is a word with $\tau$ timefolds and $p(w)=2$.
\end{prop}
\begin{demonstration}
The latest readout in a run is a local maximum, since the positions next to the run are not yet active. Different runs have different maxima, so $p(w)\le\tau(w)$. With two maxima, take $t$ to be the earliest readout time between them. Both maxima are then active and lie in different runs. For the last claim, start with the time ranks $(3,1,2)$ and append two earlier readouts in increasing order,
\begin{equation}\label{eq:foldword}
 (3,1,2)\ \longrightarrow\ (5,3,4,1,2)\
 \longrightarrow\ (7,5,6,3,4,1,2)\ \longrightarrow\ \cdots .
\end{equation}
Each step adds a timefold. By the time either new readout becomes active, the previous readouts already form a single run.
\end{demonstration}

The two counts first differ for five readouts. Of the 16 orders with three timefolds, $3!\,2!=12$ alternate between the three latest and the two earliest readouts. Only these have $p(w)=3$.

\subsection{The odd rule on one timefold}\label{ss:onefold}

We first fix the graph and vary the order of the observables. We let $d_v$ count the black lines leaving $v$. The lines outside $K$ carry $C_{\to}$. For $J\subseteq K$, let $Q_J$ retain all vertices and just the lines in $J$.

\begin{theorem}[Parity]\label{thm:parity}
The integer $I_w(K)$ in Eq.~\eqref{eq:scale} satisfies
\begin{align}
 I_w(K)&=2^{-N}\sum_{J\subseteq K}(-1)^{m-|J|}2^{|J|}R_w(Q_J),\label{eq:I}\\
 I_w(K)&\equiv\prod_{v\notin M}d_v\pmod 2 . \label{eq:parity}
\end{align}
Thus $\WB_w(K)\ne0$ for \emph{every} order of the observables if and only if $d_v$ is odd at every interaction.
\end{theorem}

\begin{demonstration}
Let $G^{(B)}$ have blue lines $B\subseteq\E$ and all other lines red. Since $R_e=C_{\to,e}+\ii G_{{\rm black},e}/2$ and $B_e=C_{\to,e}-\ii G_{{\rm black},e}/2$, we find
\begin{equation}\label{eq:had}
 \WB_w(K)=\ii^{-N}(\ii/2)^m
  \sum_{B\subseteq\E}(-1)^{|B\cap K|}W_w(G^{(B)}).
\end{equation}
In Eq.~\eqref{eq:word} fix the deleted set $B_0\subseteq B$ and put $J=\E\setminus B_0$. On each retained line the two colors add for the black part and cancel for the symmetric part. Thus
\begin{equation}
 \sum_{B\supseteq B_0}(-1)^{|B\cap K|+|B|-|B_0|}
 =(-1)^{|B_0\cap K|}2^{|J|}\ind_{\{J\subseteq K\}} .
\end{equation}
For $J\subseteq K$ we have $|B_0\cap K|=m-|J|$. This gives Eq.~\eqref{eq:scale} with $I_w$ as in Eq.~\eqref{eq:I}. The symmetric lines still enter the value of the diagram.

Every interaction must emit at least one line in $J$. Hence $|J|\ge N$ and $I_w$ is an integer. Modulo two only $|J|=N$ survives. We then choose one outgoing line at each interaction and none at the marks. No path can start at a mark, so all $\prod_{v\notin M}d_v$ choices contribute for every $w$.

If every interaction has odd black out-degree, $I_w$ is odd for every word. Conversely, order the readouts by decreasing time. Every path between readouts now runs from right to left in the word, so the sum factors. At an interaction of black out-degree $d$ we find
\begin{equation}
 \sum_{j=1}^{d}\binom dj(-1)^{d-j}2^j=1-(-1)^d .
\end{equation}
At a mark we include $j=0$ as well and get one. A single even $d$ at an interaction therefore gives zero in this order.
\end{demonstration}

\begin{cor}[Parallel lines]\label{cor:parallel}
Removing a pair of parallel black lines leaves $I_w$ unchanged and removes a factor $-1/4$ from $\WB_w$. If $\WB_w\ne0$ and $d_v$ is even at an interaction $v$, a black path from $a_i$ to $a_j$ with $i<j$ must pass through $v$. In particular $m\ge N+2$.
\end{cor}
\begin{demonstration}
For $s$ parallel lines, $R_w$ depends only on whether we keep at least one. The empty and nonempty choices weigh $(-1)^s$ and $1-(-1)^s$, both unchanged under $s\mapsto s-2$. If no forbidden path passes through $v$, we can sum over its outgoing lines independently, giving $1-(-1)^{d_v}=0$. A nonzero term thus needs a second line out of $v$ and a line out of a mark in addition to one per interaction.
\end{demonstration}

For the unmarked rule see Ref.~\cite{Diagrammar}, Fig.~9, and Ref.~\cite{ClassicalLimit}, Eq.~(5.82) and footnote~21. Adding a pair gives $1/4$ in the latter convention and $(\ii/2)^2=-1/4$ in Eq.~\eqref{eq:scale}.

We now fix the order of the observables and vary the graph. We would like to know when we can discard a graph as soon as one interaction has even black out-degree. For distinct times, we say that $w$ has one timefold~\cite{Haehl} if the times first increase and then decrease, with either side allowed to be empty. Equivalently, the readouts later than any given time form a single run, if there are any.

\begin{theorem}[Fixed word]\label{thm:onefold}
For a word with one timefold and peak at $j$,
\begin{equation}\label{eq:onefold}
 I_w(K)=(-1)^{\sum_{i<j}d_{a_i}}\,
         \prod_{v\notin M}\ind_{\{d_v\ {\rm odd}\}} .
\end{equation}
For any other word there is a graph with an even $d_v$ at an interaction and $\WB_w(K)\ne0$.
\end{theorem}
\begin{demonstration}
With a single run every interaction has only one place to go, and Eq.~\eqref{eq:run} asks for an odd number of black lines. A readout to the left of the peak has all later readouts on its right and contributes $(-1)^{d_{a_i}}$. At or to the right of the peak all later readouts lie to the left and there is no sign.

If the condition fails, some $a,b,c$ occur in this order with $b$ the earliest. Take the tree in Fig.~\ref{fig:lead} with all three lines black and $u$ between $b$ and the other two in time, leaving the other marks isolated. The readouts $a$ and $c$ now lie in two different runs at time $t_u$. If we place $u$ with $a$, its line to $c$ goes to the right. If we place it with $c$, the line from $b$ does. Each placement gives a single minus sign, and we find
\begin{equation}
 I_w=-2,\qquad \WB_w=\tfrac12 ,
\end{equation}
as in Fig.~\ref{fig:lead}, although two black lines leave $u$.
\end{demonstration}

The odd rule of Eq.~\eqref{eq:shot} still holds at each commutator. In the product, a line joining two factors can also be black. For thermal correlators on several folds see Ref.~\cite{CCL}. In the augmented Keldysh formalism a propagator between copies has a spectral part~\cite[Eq.~(10)]{AFI}.

\subsection{Two runs and more}\label{ss:tworuns}

With two runs we may have a choice at every interaction, which gives up to $2^N$ terms. We can still do the whole sum at once by Gaussian elimination.

\begin{theorem}[Two runs]\label{thm:binary}
Fix a word $w$ and distinct readout times. Then
\begin{equation}\label{eq:binary}
 p(w)\leq 2
 \quad\Longleftrightarrow\quad
 I_w(K)\in\{0\}\cup\{\pm 2^r\mid r\in\mathbb Z_{\geq0}\}
 \quad\text{for all }G,K .
\end{equation}
Here $G$ ranges over labeled time graphs with these readouts and $K\subseteq E(G)$. For $p(w)\leq2$ binary Gaussian elimination gives $I_w(K)$ at any loop order.
\end{theorem}

\begin{demonstration}
Suppose $p(w)\leq2$. An interaction with no active run gives zero. With two runs write $x_u=0,1$ for placing $u$ on the left or right. With one run set $x_u=0$. We have one variable for each of the $N_2$ interactions at which two runs are active.

At an interaction $u$ let $s_u(x)$ count the outgoing black lines ending in the right run, with $s_u=0$ for a single run. At a readout $a_j$ let $s_{a_j}(x)$ count the outgoing black lines ending to the right of $j$ before we activate it. We count modulo two, including multiplicities. Notice that each $s_u$ and each $s_{a_j}$ is affine. A line ending at $v$ contributes a constant if $v$ had only one choice or if its two choices now lie on the same side. Otherwise it contributes $x_v$, since runs can merge but can neither split nor change places.

At an interaction $u$ with $d_u$ outgoing black lines, the parity in the chosen run is $d_u+s_u$ on the left and $s_u$ on the right. By Eq.~\eqref{eq:run} we need
\begin{equation}\label{eq:mod}
 d_u x_u+s_u(x){}\equiv{}1+d_u\pmod 2\qquad (u\notin M) .
\end{equation}
On these solutions the sign exponent in Eq.~\eqref{eq:run} reduces to $(1+x_u)s_u=(1+x_u)(1+d_u)$ since $x_u^2=x_u$. Writing Eq.~\eqref{eq:mod} as $\mathsf Ax=\mathsf c$ modulo two, we thus find
\begin{equation}\label{eq:phase}
 I_w(K)=\sum_{\mathsf Ax=\mathsf c}(-1)^{\ell(x)},\qquad
 \ell(x)=\sum_{a\in M}s_a(x)+
 \sum_{\substack{u\notin M\\d_u\ {\rm even}}}(1+x_u).
\end{equation}
Each solution specifies one sequence of placements in the runs. Two such sequences still count separately if their runs merge. An inconsistent system gives zero. If the linear part of $\ell$ is nonzero on $\ker\mathsf A$, translating by a vector that flips the sign pairs off all terms. Otherwise any solution $x_0$ gives
\begin{equation}\label{eq:rank}
 I_w(K)=(-1)^{\ell(x_0)}2^{N_2-\operatorname{rank}\mathsf A},
\end{equation}
with the rank taken modulo two.

Conversely, if $p(w)\geq3$, we can insert $u$ between readout times with at least three runs active. We choose $a,c,e$ in three successive runs and $b,d$ in the intervening gaps, in word order $abcde$. As in Fig.~\ref{fig:rungraphs}, we draw the five black lines $b,d\to u$ and $u\to a,c,e$, leaving the other readouts isolated. For $u$ in the runs of $a,c,e$ the signs in Eq.~\eqref{eq:run} are $+,-,+$. The two lines out of $b,d$ cross to the right zero, one and two times, respectively. All three terms thus have sign $+1$ and $I_w=3$.
\end{demonstration}

If $d_v$ is odd at every interaction, $I_w$ is odd by Theorem~\ref{thm:parity}. For $p(w)\leq2$ it can thus only be $\pm1$, just as on one timefold. By the graph in the proof this fails for every word with $p(w)\geq3$. For any number of runs we can still do the sum by following the runs back in time (Appendix~\ref{app:algorithm}).

We can also read the sum off the black paths. We call a path forbidden if it runs from a readout to one on its right in the word without passing through a third, since $R_w$ vanishes as soon as we keep all its lines. For a set $F$ of black lines let $T(F)$ be the interactions that it touches.

\begin{cor}[Any number of runs]\label{cor:anyruns}
Let $F\subseteq K$ run over the unions of forbidden paths, the empty one included, that touch every interaction with even $d_v$ and contain no path from a readout to one on its left. Then
\begin{equation}\label{eq:anyruns}
 I_w(K)=\sum_F(-2)^{|F|-|T(F)|} .
\end{equation}
If no two forbidden paths in $K$ share an interaction, $I_w(K)$ is zero or a power of two up to a sign, for any number of runs.
\end{cor}
\begin{demonstration}
We read the word backwards, $\bar w=(a_k,\ldots,a_1)$. Reflect each position $j$ to $k+1-j$ and place every interaction in the reflected run. Reflection commutes with activating a readout and merging adjacent runs. It therefore gives a bijection of complete placement histories, including histories whose runs later merge. In Eq.~\eqref{eq:run} we then count the lines to the runs on the left. Since $k_s$ is odd, the sign changes by $(-1)^{d_u-1}$ at each interaction and by $(-1)^{d_a}$ at each readout. In total this is $(-1)^{m-N}$, and Eq.~\eqref{eq:I} for $\bar w$ becomes
\begin{equation}\label{eq:reversed}
 I_w(K)=\sum_{J\subseteq K}(-2)^{|J|-N}R_{\bar w}(Q_J) .
\end{equation}
Let $F$ be the lines of $J$ that we can reach from a readout. An interaction that we cannot reach may keep any nonempty set of its outgoing lines. If it has $d$ of them, we find
\begin{equation}
 \sum_{j=1}^{d}\binom dj(-2)^{j-1}=\frac{1-(-1)^d}{2} .
\end{equation}
This is one for odd $d$ and zero for even $d$, and only the lines of $F$ are left. Every interaction that we can reach must emit a line. Each line of $F$ thus lies on a path between two readouts, and by $R_{\bar w}$ no such path leads to the left. Cutting these paths at the readouts in between, we see that $F$ is a union of forbidden paths. Conversely, let $F$ be such a union with no path to the left. Adding a nonempty set of outgoing lines at every interaction that $F$ does not touch gives all the contributing $J$ with this $F$, since no added line can be reached from a readout. Each $J$ thus appears once, however many ways $F$ splits into paths.

Suppose no two forbidden paths share an interaction. In a union of these paths one can switch from one path to another only at a readout. Each segment between successive readouts moves strictly to the right in $w$, so a concatenation of segments also moves to the right. We may therefore choose the paths independently, counting parallel direct lines by occurrence. A path has one more line than interactions and gives a factor of $-2$. If it passes through an interaction with even $d_v$ we need it, and otherwise we may leave it out, which gives $1-2$. If an interaction with even $d_v$ lies on no forbidden path, the sum is zero.
\end{demonstration}

For two readouts the signs of the nonempty $F$ in Eq.~\eqref{eq:anyruns} are opposite to those of the domination theorem of network reliability~\cite{SatPrabhakar}, which concerns the paths from one source to one terminal.

In the graph with $I_w=3$ (Fig.~\ref{fig:rungraphs}) there are three forbidden paths, from $b$ to $c$, from $b$ to $e$ and from $d$ to $e$, and they all meet at $u$. The empty set gives one and each path gives $-2$. We can also join two paths that begin or end at the same readout. There are two such pairs, and each gives four,
\begin{equation}
 I_{abcde}=1-2\cdot3+4\cdot2=3 .
\end{equation}
Suppose instead that $b$ and $d$ each have an interaction of their own, with lines $b\to u\to a,c$ and $d\to v\to c,e$. The word still has three runs, but the two forbidden paths no longer meet. Each fork is a copy of Fig.~\ref{fig:lead}, and we find
\begin{equation}
 I_{abcde}=(-2)^2=4 .
\end{equation}
Without the overlap we would never get a three.

The Keldysh rules of Ref.~\cite[Sec.~4]{Haehl} use average and difference fields on each timefold. Here we keep the two kernels $C_{\to}$ and $G_{\rm black}$ and sum over runs. By Theorem~\ref{thm:binary}, binary Gaussian elimination applies to every word in Eq.~\eqref{eq:foldword}, however many times we fold the contour.

\paragraph{Five readouts.}
We keep the graph in the proof of Theorem~\ref{thm:binary} and interchange $b$ and $e$ as in Fig.~\ref{fig:runs}, with $u$ right after the two earliest readouts. Place $u$ with one of its targets $a,c,e$. Each of $b,d$ to its left and each of the other two targets to its right gives a minus sign. Since there are two other targets, counting those on the left gives the same sign. The sign thus depends only on the position in the word,
\begin{equation}
 w=(w_1,\ldots,w_5),\qquad
 I_w=\sum_{j\,:\,w_j\in\{a,c,e\}}(-1)^{j-1},
 \qquad \WB_w=\frac{I_w}{16} .
\end{equation}
The sum is three precisely when $a,c,e$ occupy the three odd positions, that is, when there are three runs. Otherwise it is plus or minus one. In Fig.~\ref{fig:rungraphs} only the term from $e$ changes sign.

\begin{figure}[!htbp]
\centering
\begin{tikzpicture}[qdiagram,line width=.65pt]
 \path (-9.34267,0);
 \begin{scope}
  \node at (5,20) {\textsc{in}};
  \node at (73,20) {\textsc{out}};
  \draw[ruleline] (-9,10)--(19,10) (59,10)--(87,10);
  \node[sqv,minimum size=3.9pt] (b) at (5,4) {};
  \node[sqv,minimum size=3.9pt] (d) at (5,-21) {};
  \node[dotv,minimum size=3.6pt] (u) at (39,-8.5) {};
  \node[sqv,minimum size=3.9pt] (a) at (73,4) {};
  \node[sqv,minimum size=3.9pt] (c) at (73,-8.5) {};
  \node[sqv,minimum size=3.9pt] (e) at (73,-21) {};
  \draw[midwayarrow=.534] (b) .. controls (21,4) and (30,1.25) .. (u);
  \draw[midwayarrow=.534] (d) .. controls (21,-21) and (30,-18.25) .. (u);
  \draw[midwayarrow=.604] (u) .. controls (48,1.25) and (57,4) .. (a);
  \draw[midwayarrow=.57] (u)--(c);
  \draw[midwayarrow=.604] (u) .. controls (48,-18.25) and (57,-21) .. (e);
  \foreach \v in {b,d} \node[left=2.5pt] at (\v.west) {$\v$};
  \foreach \v in {a,c,e} \node[right=2.5pt] at (\v.east) {$\v$};
  \node[above=4.8pt] at (u) {$u$};
 \end{scope}
 \begin{scope}[xshift=110pt]
 \draw[ruleline] (0,10)--(245,10);
 \foreach \x/\h/\m/\n in {22/w/aecdb/abcde,62/{p(w)}/2/3,98/a/{+1}/{+1},126/c/{+1}/{+1},154/e/{-1}/{+1},190/{I_w}/1/3,229/{\WB_w}/{1/16}/{3/16}}{
  \node at (\x,20) {$\h$};
  \node at (\x,0) {$\m$};
  \node at (\x,-19) {$\n$};}
 \draw[ruleline] (81,27)--(81,-26) (170,27)--(170,-26);
 \end{scope}
\end{tikzpicture}
\caption{\label{fig:rungraphs}The columns $a,c,e$ give the contributions to $I_w$ from placing $u$ with each readout.}
\end{figure}

\paragraph{Double commutators.}
Let $B$ precede all interactions and $A,C$ follow them. In the scattering limit we may take
\begin{equation}\label{eq:inlimit}
 A=S^{-1}\bar A S,\qquad B=\bar B,\qquad C=S^{-1}\bar C S .
\end{equation}
Consider a connected tree with at least one interaction and one line at each of the three linear readouts. By Eq.~\eqref{eq:shot} each interaction needs a black line within its block. Each of the two commutators in $[A,[B,C]]$ needs a further black line between blocks. This accounts for all $N+2$ lines, so every line is black.

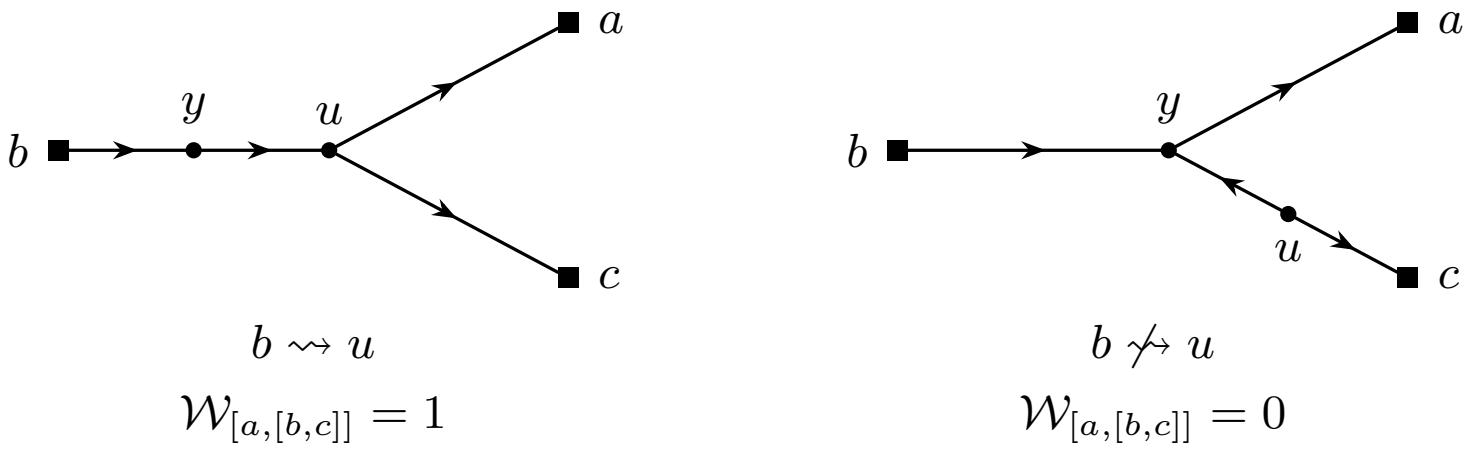
\begin{figure}[htbp]
\centering
\begin{tikzpicture}[qdiagram,line width=.62pt]
  \foreach \shift/\panel in {0/0,158/1}{
    \begin{scope}[xshift=\shift pt]
      \node[sqv,minimum size=3.9pt] (b) at (-51,0) {};
      \node[sqv,minimum size=3.9pt] (a) at (45,24) {};
      \node[sqv,minimum size=3.9pt] (c) at (45,-24) {};
      \node[left=2.7pt] at (b.west) {$b$};
      \node[right=2.7pt] at (a.east) {$a$};
      \node[right=2.7pt] at (c.east) {$c$};
      \ifnum\panel=0
        \node[dotv,minimum size=3.05pt] (y) at (-25.5,0) {};
        \node[dotv,minimum size=3.05pt] (u) at (0,0) {};
        \draw[midwayarrow=.59] (b)--(y);
        \draw[midwayarrow=.59] (y)--(u);
        \draw[midwayarrow=.545] (u)--(a);
        \draw[midwayarrow=.545] (u)--(c);
        \node[above=4pt] at (u) {$u$};
      \else
        \node[dotv,minimum size=3.05pt] (y) at (0,0) {};
        \node[dotv,minimum size=3.05pt] (u) at (22.5,-12) {};
        \draw[midwayarrow=.545] (b)--(y);
        \draw[midwayarrow=.545] (y)--(a);
        \draw[midwayarrow=.59] (u)--(y);
        \draw[midwayarrow=.59] (u)--(c);
        \node[below=4pt] at (u) {$u$};
      \fi
      \node[above=4pt] at (y) {$y$};
      \node[anchor=base] at (-3,-39) {$b\ifnum\panel=1\not\fi\rightsquigarrow u$};
      \node[anchor=base] at (-3,-52.2375)
        {$\mathcal W_{[a,[b,c]]}=\ifnum\panel=0 1\else 0\fi$};
    \end{scope}}
\end{tikzpicture}
\caption{\label{fig:tree}The path from $b$ reaches the fork $u$ on the left and joins a branch at $y$ on the right.}
\end{figure}

Since $b$ emits one line and $a,c$ emit none, positive out-degree at every interaction leaves a single fork $u$ with two outgoing lines (Fig.~\ref{fig:tree}). If $b$ cannot reach $u$, Corollary~\ref{cor:parallel} gives zero. Otherwise the path from $b$ splits at $u$ and the two branches end at $a$ and $c$. In Eq.~\eqref{eq:I} each of the other interactions must keep its only outgoing line. This leaves a sum over the line out of $b$ and the two out of $u$, precisely as in Fig.~\ref{fig:lead}. We again find one half, and exchanging $a$ and $c$ leaves it unchanged. Both $acb$ and $bca$ have one timefold and give zero by Eq.~\eqref{eq:onefold}. Thus
\begin{equation}\label{eq:trunk}
\begin{aligned}
 \WB_{[a,[b,c]]}
 &=\WB_{abc}-\WB_{acb}-\WB_{bca}+\WB_{cba}\\
 &=\ind_{\{m=N+2\}}\,
   \ind_{\{d_v>0\ \forall v\notin M\}}\,
   \ind_{\{b\rightsquigarrow u\}} .
\end{aligned}
\end{equation}
The first two conditions leave a single fork $u$, and if either fails the coefficient is zero. This coefficient multiplies $\hbar^2$ and the product of retarded kernels. Other slots may remain uncontracted in the normal symbol.

\begin{cor}[Tree sum]\label{cor:tree}
On an undirected tree with $a,b,c$ as leaves, just one orientation has nonzero weight in $[A,[B,C]]$. It has weight one. Here we keep the linear readouts and time assumptions above. In a fixed time ordering the arrows must agree with that ordering. The arrows run from $b$ to the fork $u$ and from $u$ to $a$ and $c$. All other lines point toward these paths.
\end{cor}
\begin{demonstration}
In Eq.~\eqref{eq:trunk} every interaction except $u$ emits exactly one line. Following the two lines out of $u$ we end at $a$ and $c$, since $b$ has no incoming line and the branches of a tree cannot meet again. Thus $u$ is the vertex where the paths joining $a,b,c$ meet, which fixes the arrows on them. From any other interaction the single outgoing line leads to one of these paths. Conversely these arrows satisfy all the conditions in Eq.~\eqref{eq:trunk}.
\end{demonstration}

On a loop graph with $a,b,c$ as leaves we find the same trees. Each interaction and each of the two commutators needs an odd number of black lines, so $m$ exceeds $N+2$ by an even number. At one loop there is just one line more than $N+2$, and hence exactly one line is symmetric. Each black component contains a readout, since a component of interactions alone would have an unmarked sink. The two commutators join the three readout blocks by black lines, so the black lines connect all the vertices. They thus form a tree as in Corollary~\ref{cor:tree}. The double commutator is the sum over those choices of the symmetric line that leave a connected black tree with the prescribed arrows, and each term has weight one. At two loops other weights appear (Appendix~\ref{app:algorithm}).

\section{Examples}\label{sec:example}

The rules of Sec.~\ref{sec:words} hold graph by graph, but a correlator is a sum of many terms. We first check that we can still see them in the sum. For this we take an oscillator, where we can choose the times so that only the black lines remain, and go from one run to three (Sec.~\ref{ss:checks}). We then ask where the rules are of use (Secs.~\ref{ss:square} and~\ref{ss:oto}). The squared commutator and an out-of-time-order amplitude both have at most two runs, and in the amplitude the rules tell us which poles change sides.

\subsection{One, two and three runs}\label{ss:checks}

We start with the Hamiltonian of a free oscillator,
\begin{equation}
 H_0=\frac{p^2}{2M_0}+\frac12M_0\omega_0^2q^2 .
\end{equation}
With $q_j=q(t_j)$, the commutator and the vacuum contraction are
\begin{equation}\label{eq:propq}
\begin{aligned}
 G_{js}&=\frac{[q_j,q_s]}{\ii\hbar}
        =-\frac{\sin\theta_{js}}{M_0\omega_0},\\
 \Delta_{js}&=\Av{q_jq_s}_0=\frac{\hbar e^{-\ii\theta_{js}}}{2M_0\omega_0}
            =F_{js}+\frac{\ii\hbar}{2}\,G_{js},
\end{aligned}
\end{equation}
where $\theta_{js}=\omega_0(t_j-t_s)$ and $F_{js}=\operatorname{Re}\Delta_{js}$ is the symmetric part. Here we keep the powers of $\hbar$ that we left out of the graph coefficients in Sec.~\ref{sec:operators}.

\begin{figure}[!htbp]
\centering
\begin{tikzpicture}[qdiagram]
 \foreach \y/\j/\block in {0/0/{\{3\}},-73/1/{\{1,3\}}}{
  \begin{scope}[yshift=\y pt]
  \node at (17,0) {$A=\block$};
  \foreach \x/\k in {90/0,184/1}{
   \begin{scope}[xshift=\x pt]
   \vdotat{i}{-21,-13}\vdotat{j}{21,-13}\vmarkat{k}{0,14}
   \vat{i}{left=1pt}{1}\vat{j}{right=1pt}{2}\vat{k}{above=1pt}{3}
   \ifnum\k=0
     \blackedge{j}{k}
     \ifnum\j=0
       \blackedge{i}{j}\cutedge{i}{k}
       \node at (0,-29) {$G_{21}G_{32}F_{31}$};
     \else
       \blackedge{i}{k}\cutedge{i}{j}
       \node at (0,-29) {$G_{31}G_{32}F_{21}$};
     \fi
   \else
     \blackedge{i}{j}\blackedge{i}{k}\cutedge{j}{k}
     \node at (0,-29) {$G_{21}G_{31}F_{32}$};
   \fi
   \end{scope}}
  \node at (137,-1) {$\ifnum\j=0 +\else-\fi$};
  \end{scope}}
 \draw[region] (150,-112) rectangle (218,29);
\end{tikzpicture}
\caption{\label{fig:osc}The two splits in Eq.~\eqref{eq:splitq}. The two terms in the dashed box cancel.}
\end{figure}
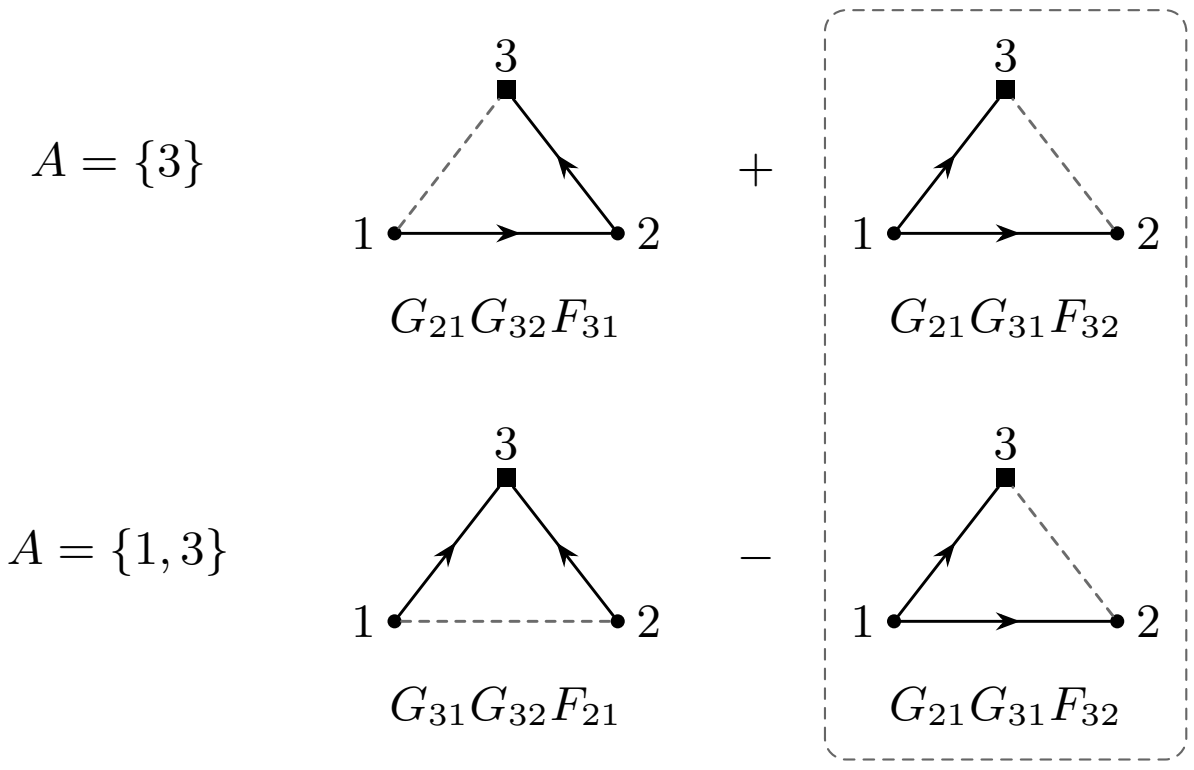

\paragraph{One-loop response.}
A single observable has only one run. We couple impulses to a quadratic operator at two times and measure it at a third, later time,
\begin{equation}
 O_j=\tfrac12\,{:}q_j^2{:},\qquad t_1<t_2<t_3 .
\end{equation}
Normal ordering removes self-contractions. Commuting twice, we find the vacuum response
\begin{equation}\label{eq:triangle}
\begin{aligned}
 \frac{[O_3,O_2]}{\ii\hbar}&=\tfrac12\,G_{32}\{q_3,q_2\},\\
 \frac{\Av{[[O_3,O_2],O_1]}_0}{(\ii\hbar)^2}
   &=G_{32}(G_{21}F_{31}+G_{31}F_{21})\\
   &=\frac{\hbar}{2(M_0\omega_0)^3}\,
    \sin\theta_{32}\,\sin(\theta_{31}+\theta_{21}).
\end{aligned}
\end{equation}
This is the triangle in Fig.~\ref{fig:tri}. In the black--cut basis the two splits in Fig.~\ref{fig:osc} give
\begin{align}
 A=\{3\}\quad& G_{21}(G_{32}F_{31}+G_{31}F_{32}),\nonumber\\
 A=\{1,3\}\quad& G_{31}(G_{32}F_{21}-G_{21}F_{32}).\label{eq:splitq}
\end{align}
Notice that the second term in each line has two black lines leaving vertex~1. These terms cancel in the sum, leaving one black line out of each interaction, as expected for a single observable. We thus recover Eq.~\eqref{eq:triangle} with one power of Planck's constant.

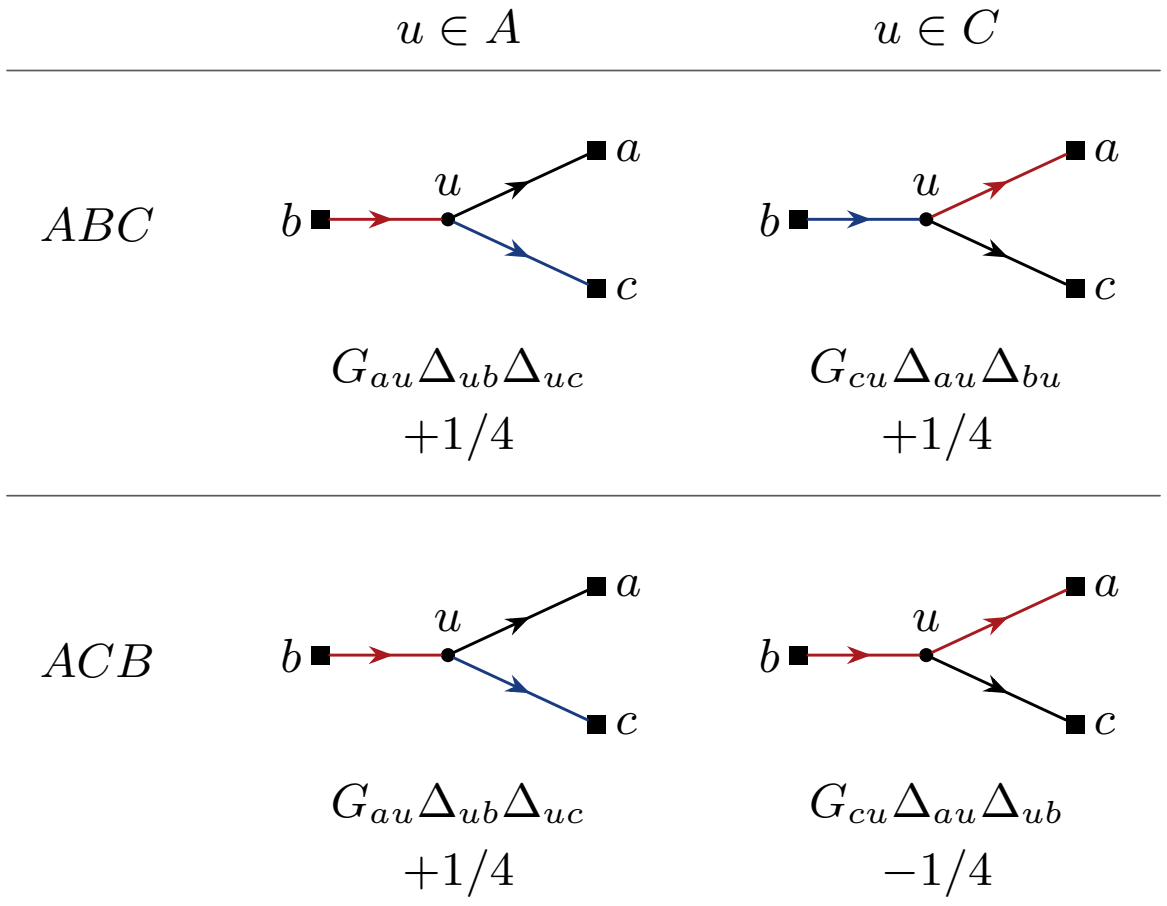
\begin{figure}[!htbp]
\centering
\begin{tikzpicture}[qdiagram]
\node at (85,13) {$u\in A$};\node at (175,13) {$u\in C$};
\draw[ruleline] (0,5)--(217,5);
\foreach \y/\j/\word in {0/0/ABC,-82/1/ACB}{
 \begin{scope}[yshift=\y pt]
 \node at (17,-24) {$\word$};
 \foreach \x/\k in {85/0,175/1}{
  \begin{scope}[xshift=\x pt,yshift=-23pt]
  \vmarkat{b}{-26,0}\vdotat{u}{-2,0}
  \vmarkat{a}{26,13}\vmarkat{c}{26,-13}
  \vat{b}{left=1pt}{b}\vat{u}{above=2pt}{u}
  \vat{a}{right=1pt}{a}\vat{c}{right=1pt}{c}
  \ifnum\k=0
    \rededge{b}{u}\blackedge{u}{a}\blueedge{u}{c}
    \node at (0,-28) {$G_{au}\Delta_{ub}\Delta_{uc}$};
    \node at (0,-41) {$+1/4$};
  \else
    \rededge{u}{a}\blackedge{u}{c}
    \ifnum\j=0
     \blueedge{b}{u}
     \node at (0,-28) {$G_{cu}\Delta_{au}\Delta_{bu}$};
     \node at (0,-41) {$+1/4$};
    \else
     \rededge{b}{u}
     \node at (0,-28) {$G_{cu}\Delta_{au}\Delta_{ub}$};
     \node at (0,-41) {$-1/4$};
    \fi
  \fi
  \end{scope}}
 \ifnum\j=0 \draw[ruleline] (0,-75)--(217,-75);\fi
 \end{scope}}
\end{tikzpicture}
\caption{\label{fig:pulse}The pulse acts on $A$ or $C$. The numbers give the coefficients of $\hbar^2G_{au}G_{cu}G_{ub}$.}
\end{figure}

\paragraph{Cubic pulse.}
We return to Fig.~\ref{fig:lead} and apply a cubic pulse after the earliest of three position readouts. The pulse leaves this readout unchanged and shifts the two later ones. To first order we have
\begin{equation}
 \lambda V_u=\frac{\lambda}{3!}\,{:}q_u^3{:},\qquad
 \delta q_j=\frac{\lambda}{2}\,G_{ju}\,{:}q_u^2{:},\qquad t_b<t_u<t_a<t_c .
\end{equation}
With the pulse on, we define the three readouts as
\begin{equation}
 A=q_a+\delta q_a,\qquad B=q_b,\qquad C=q_c+\delta q_c .
\end{equation}
Contracting in the initial vacuum, we find
\begin{align}
 \partial_\lambda\Av{ABC}_0\big|_0
   &=G_{au}\Delta_{ub}\Delta_{uc}+G_{cu}\Delta_{au}\Delta_{bu},\label{eq:abc}\\
 \partial_\lambda\Av{ACB}_0\big|_0
   &=G_{au}\Delta_{ub}\Delta_{uc}+G_{cu}\Delta_{au}\Delta_{ub}.\label{eq:acb}
\end{align}
Exchanging the last two factors simply reverses the last contraction in the second term. By Eq.~\eqref{eq:propq} this reverses the sign of the fully retarded part of that term. The two contributions add in Eq.~\eqref{eq:abc} and cancel in Eq.~\eqref{eq:acb} (Fig.~\ref{fig:pulse}).

We can see the same cancellation in the full correlator by choosing the times so that every symmetric contraction with the pulse vanishes. For instance, we find
\begin{equation}\label{eq:quarter}
 \partial_\lambda\Av{ABC}_0\big|_0
       =\frac{\hbar^2}{2(M_0\omega_0)^3},\quad
 \partial_\lambda\Av{ACB}_0\big|_0=0
 \quad\text{at}\quad \omega_0(t_b,t_u,t_a,t_c)=\pi(0,\tfrac12,1,2).
\end{equation}
In the double commutator the symmetric parts cancel for any times in the same order. Without the pulse the inner commutator is central, so only its derivative contributes,
\begin{equation}\label{eq:double}
 \partial_\lambda [B,C]\big|_0=-\ii\hbar\,G_{cu}G_{ub}\,q_u,\qquad
 \partial_\lambda [A,[B,C]]\big|_0
     =\hbar^2 G_{au}G_{cu}G_{ub} .
\end{equation}
This is Eq.~\eqref{eq:trunk} for a single interaction, where the line from the earliest readout reaches the fork directly. The result is a number, so it is independent of the initial state.

For a free scalar field we smear the cubic pulse over spacetime. The pulse and the double commutator become
\begin{equation}
\begin{aligned}
 \lambda V&=\frac{\lambda}{3!}\int\dd^d u\,h(u)\,{:}\phi(u)^3{:},\\
 \partial_\lambda [A,[B,C]]\big|_0
   &=\hbar^2\int\dd^d u\,h(u)\,G_{au}G_{cu}G_{ub} .
\end{aligned}
\end{equation}
We integrate over the future of the earliest readout and the common past of the other two. The result can thus survive even when these two are spacelike separated and commute. We smear the linear readouts separately, the earliest before the support of the pulse and the other two after it.

\paragraph{Three runs.}
Three runs take at least five readouts. To see the factor of three in Fig.~\ref{fig:rungraphs} in the full correlator, we take five position readouts and a quintic pulse. We again choose the times so that every symmetric contraction with the pulse vanishes,
\begin{equation}
 \lambda V_u=\frac{\lambda}{5!}\,{:}q_u^5{:},\qquad
 \omega_0(t_d,t_b,t_u,t_e,t_c,t_a)=\pi(0,1,\tfrac32,2,3,4).
\end{equation}
Only the three later readouts vary. Varying any one of them leaves four powers of the position at the pulse, one for each of the other four readouts. All five lines are black and we find
\begin{equation}\label{eq:fivepulse}
 \left.\partial_\lambda\Av{ABCDE}_0\right|_0
 =3\left.\partial_\lambda\Av{AECDB}_0\right|_0
 =-\frac{3\hbar^4}{16(M_0\omega_0)^5}.
\end{equation}

\subsection{The squared commutator}\label{ss:square}

Chaos in a many-body system shows up in the growth of a commutator between an early operator $V$ and a late operator $W$. We split equal times slightly and number the operators in the order of the product,
\begin{equation}\label{eq:square}
 [W_1,V_1]\,[W_2,V_2]=W_1V_1W_2V_2-V_1W_1W_2V_2-W_1V_1V_2W_2+V_1W_1V_2W_2 .
\end{equation}
None of the four words has more than two runs, so Theorem~\ref{thm:binary} applies to each of them. Four powers of two need not add up to a power of two, but here they do. We keep the two commutators as two groups, even when there is only one run. Every interaction, however early, belongs to one group or the other. We fix this choice and exchange the two readouts of a group. The lines between the groups stay the same, and in either order the group fits on one timefold. By Theorem~\ref{thm:onefold} each interaction then sends an odd number of black lines into its own group. If $k_i$ black lines lead from $V_i$ into its own group, the exchanges give
\begin{equation}
 \prod_{i=1,2}\left[1-(-1)^{k_i}\right]=
 \begin{cases}
 4&\text{if $k_1$ and $k_2$ are odd},\\
 0&\text{otherwise}.
 \end{cases}
\end{equation}
The two early readouts thus obey the odd rule as well.

It remains to add up the choices. We write $x_z=0,1$ for a vertex $z$ in the first or second group and let $s_z$ count its black lines into the second. The odd rule is then Eq.~\eqref{eq:mod}, now at every vertex except $W_1$ and $W_2$. Each black line from the first group to the second gives a minus sign. Using Eq.~\eqref{eq:mod}, we find the exponent
\begin{equation}
 \sum_z(1+x_z)s_z{}\equiv{}s_{W_1}+\sum_{z\ne W_1,W_2}(1+x_z)(1+d_z)\pmod 2 .
\end{equation}
The first term counts the lines from $W_1$ if it is earlier than $W_2$. The exponent is affine, just as in Eq.~\eqref{eq:phase}, so the terms cancel or all have the same sign. For each graph and each choice of black lines the four words add up to zero or a power of two, up to a phase, at any loop order.

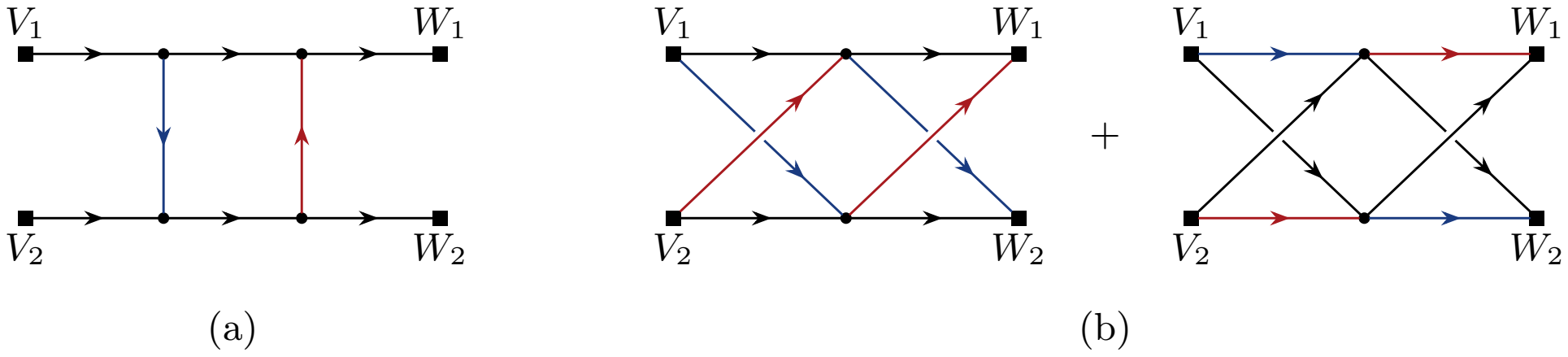
\begin{figure}[!htbp]
\centering
\begin{tikzpicture}[qdiagram]
 \newcommand{\crossgap}{\draw[white,line width=3pt,line cap=butt] ($(vb)!.42!(u)$)--($(vb)!.58!(u)$) ($(y)!.42!(wa)$)--($(y)!.58!(wa)$);}
 \begin{scope}
  \vmarkat{va}{0,19}\vdotat{xa}{32,19}\vdotat{xb}{64,19}\vmarkat{wa}{96,19}
  \vmarkat{vb}{0,-19}\vdotat{ya}{32,-19}\vdotat{yb}{64,-19}\vmarkat{wb}{96,-19}
  \blackedge{va}{xa}\blackedge{xa}{xb}\blackedge{xb}{wa}
  \blackedge{vb}{ya}\blackedge{ya}{yb}\blackedge{yb}{wb}
  \blueedge{xa}{ya}\rededge{yb}{xb}
  \vat{va}{above=1pt}{V_1}\vat{wa}{above=1pt}{W_1}
  \vat{vb}{below=1pt}{V_2}\vat{wb}{below=1pt}{W_2}
  \node at (48,-45) {(a)};
 \end{scope}
 \foreach \x/\j in {150/0,270/1}{
 \begin{scope}[xshift=\x pt]
  \vmarkat{va}{0,19}\vmarkat{vb}{0,-19}\vdotat{u}{40,19}\vdotat{y}{40,-19}
  \vmarkat{wa}{80,19}\vmarkat{wb}{80,-19}
  \ifnum\j=0
   \blackedge{va}{u}\blackedge{u}{wa}\blackedge{vb}{y}\blackedge{y}{wb}
   \draw[blueline=.77] (va)--(y);\draw[blueline=.77] (u)--(wb);
   \crossgap\draw[redline=.77] (vb)--(u);\draw[redline=.77] (y)--(wa);
  \else
   \draw[blueline] (va)--(u);\draw[redline] (u)--(wa);
   \draw[redline] (vb)--(y);\draw[blueline] (y)--(wb);
   \draw[blackline=.77] (va)--(y);\draw[blackline=.77] (u)--(wb);
   \crossgap\draw[blackline=.77] (vb)--(u);\draw[blackline=.77] (y)--(wa);
  \fi
  \vat{va}{above=1pt}{V_1}\vat{wa}{above=1pt}{W_1}
  \vat{vb}{below=1pt}{V_2}\vat{wb}{below=1pt}{W_2}
 \end{scope}}
 \node at (250,0) {$+$};\node at (250,-45) {(b)};
\end{tikzpicture}
\caption{\label{fig:square}(a) A ladder in the squared commutator. (b) Two placements that add up when every line is black.}
\end{figure}

Lines between the two groups are ordinary contractions with the first group on the left. In the ladder of Fig.~\ref{fig:square}(a) there is only one way to place the interactions. We find retarded lines on the rails and Wightman functions on the rungs. This is the structure of the ladder diagrams that govern the growth at weak coupling~\cite[Sec.~2]{Stanford}. The two rails are simply the two commutators.

In Fig.~\ref{fig:square}(b) either interaction can join $W_1$, as long as the other one joins $W_2$. When every line is black the two placements have the same sign and add up. If we then connect the two interactions by another black line, they cancel.

\subsection{An out-of-time-order amplitude}\label{ss:oto}

With Corollary~\ref{cor:tree} we can read off the pole prescriptions before computing any cuts. For a massive scalar field with a quartic interaction, take
\begin{equation}\label{eq:otoops}
 A=S^{-1}a_{k_1}S,\qquad B=a_p^\dagger,\qquad C=S^{-1}a_{k_2}S,\qquad
 |q\rangle=a_q^\dagger|0\rangle ,
\end{equation}
where
\begin{equation}
 \bar H_I(t)=\frac{g}{4!}\int\dd^{d-1}x\,{:}\phi(x)^4{:},\qquad
 [\phi(x),a_p^\dagger]=\hbar e^{-\ii p\cdot x},\qquad p^2=\mu^2>0 .
\end{equation}
All external momenta are future directed and on shell. We normalize the scattering matrix to leave the vacuum and one-particle states unchanged. With the commutator
\begin{equation}\label{eq:otonorm}
 [a_k,a_p^\dagger]=\hbar\,(2\pi)^{d-1}\,2p^0\,\delta^{(d-1)}(\mathbf k-\mathbf p),
\end{equation}
the sum over one-particle states carries a factor of $1/\hbar$.

The double commutator has four terms,
\begin{equation}\label{eq:fourterms}
 [A,[B,C]]=ABC-ACB-BCA+CBA .
\end{equation}
Between the vacuum and a one-particle state only the second contributes to the connected part. We simply get minus the two-to-two amplitude. With one more particle on each side, write
\begin{equation}\label{eq:otoamp}
 \langle q'|[A,[B,C]]|q_1q_2\rangle_{\rm conn}^{\rm tree}
 =\ii\hbar^5g^2(2\pi)^d\delta^{(d)}(p+q_1+q_2-k_1-k_2-q')\,\mathcal C .
\end{equation}
Choosing the two legs that meet the created particle at the same vertex gives ten trees. For a momentum along the retarded arrow the denominator is
\begin{equation}
 \ell^2-\mu^2+\ii0\,\mathrm{sgn}(\ell^0).
\end{equation}
At a pole the energy flowing out of the vertex along the internal line is negative precisely when both legs are outgoing, since one particle cannot decay into three. There are three such pairs. For the two particles annihilated by the readouts the arrow points \emph{into} the vertex, as both branches leave it. Thus the sign of the prescription changes only for the other two pairs, and we find
\begin{equation}\label{eq:otochannels}
 \mathcal C=\sum_{1\le r<s\le5}
 \frac{1}{(p+X_r+X_s)^2-\mu^2+\ii0\,\eta_{rs}},
\end{equation}
where
\begin{equation}
 X=(q_1,q_2,-k_1,-k_2,-q'),\qquad
 \eta_{rs}=
 \begin{cases}
 -1 &(r,s)=(3,5),(4,5),\\
 +1 &\text{otherwise}.
 \end{cases}
\end{equation}

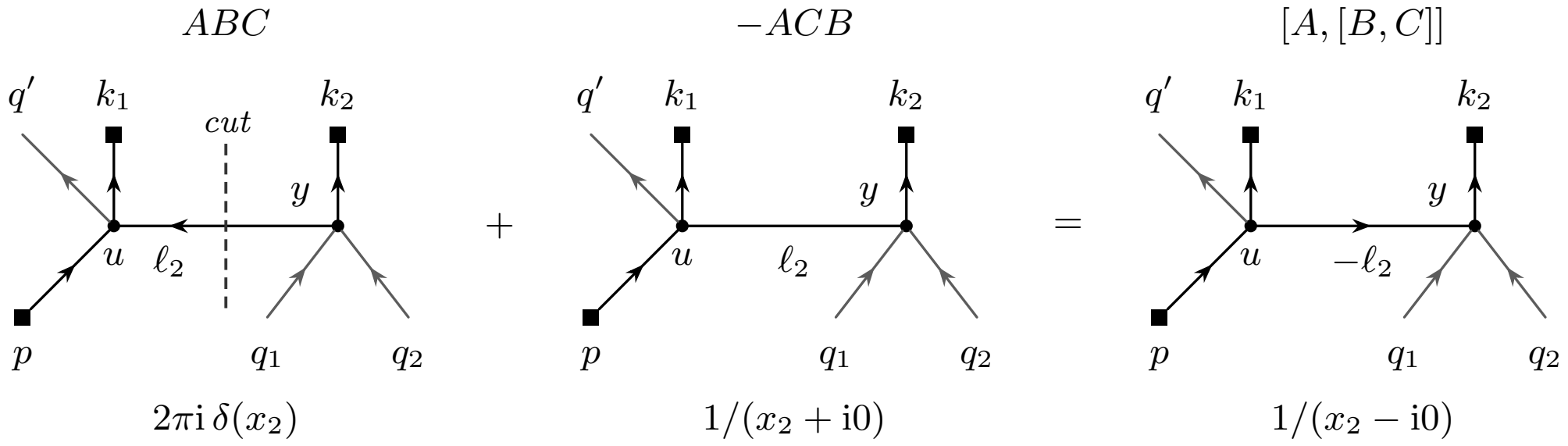
\begin{figure}[!htbp]
\centering
\begin{tikzpicture}[qdiagram,line width=.62pt]
  \foreach \offset/\panel in {0/0,137/1,274/2}{
    \begin{scope}[xshift=\offset pt]
      \node[dotv,minimum size=3.05pt] (u) at (-27,0) {};
      \node[dotv,minimum size=3.05pt] (y) at (27,0) {};
      \node[sqv,minimum size=3.9pt] (b) at (-49,-22) {};
      \node[sqv,minimum size=3.9pt] (a) at (-27,22) {};
      \node[sqv,minimum size=3.9pt] (c) at (27,22) {};
      \coordinate (qp) at (-49,22);
      \coordinate (qa) at (10,-22);
      \coordinate (qb) at (44,-22);
      \draw[midwayarrow=.57] (b)--(u);
      \draw[midwayarrow=.6] (u)--(a);
      \draw[midwayarrow=.6] (y)--(c);
      \draw[black!64,midwayarrow=.57] (u)--(qp);
      \draw[black!64,midwayarrow=.58] (qa)--(y);
      \draw[black!64,midwayarrow=.58] (qb)--(y);
      \node[anchor=base] at (-49,29) {$q'$};
      \node[anchor=base] at (-27,29) {$k_1$};
      \node[anchor=base] at (27,29) {$k_2$};
      \node[anchor=base] at (-49,-33) {$p$};
      \node[anchor=base] at (10,-33) {$q_1$};
      \node[anchor=base] at (44,-33) {$q_2$};
      \node at (-27,-7.5) {$u$};
      \node at (18,7.5) {$y$};
      \ifcase\panel
        \draw[midwayarrow=.77] (y)--(u);
        \draw[black!80,line width=.72pt,line cap=butt,
              dash pattern=on 2.8pt off 1.8pt] (0,-19.8)--(0,19.8);
        \node[font=\scriptsize\itshape] at (0,25) {cut};
        \node at (-13.5,-8.5) {$\ell_2$};
        \node[anchor=base] at (0,46) {$ABC$};
        \node[anchor=base] at (0,-49) {$2\pi\mathrm{i}\,\delta(x_2)$};
      \or
        \draw (y)--(u);
        \node at (0,-8.5) {$\ell_2$};
        \node[anchor=base] at (0,46) {$-ACB$};
        \node[anchor=base] at (0,-49) {$1/(x_2+\mathrm{i}0)$};
      \or
        \draw[midwayarrow=.54] (u)--(y);
        \node at (0,-8.5) {$-\ell_2$};
        \node[anchor=base] at (0,46) {$[A,[B,C]]$};
        \node[anchor=base] at (0,-49) {$1/(x_2-\mathrm{i}0)$};
      \fi
    \end{scope}}
  \node at (66,0) {$+$};
  \node at (203,0) {$=$};
\end{tikzpicture}
\caption{\label{fig:oto}The cut carries $\ell_2$ from $y$ to $u$. The retarded line carries $-\ell_2$ from $u$ to $y$.}
\end{figure}

We check the first of these two channels in Fig.~\ref{fig:oto}. In Eq.~\eqref{eq:fourterms} the second term gives all ten denominators with the Feynman prescription, and the third is disconnected. Reading the first term from right to left, we find two collisions joined by a cut (Appendix~\ref{app:cuts}). Unlike the cuts of Sec.~\ref{sec:operators}, this one puts the particle on shell with positive energy. Apart from momentum conservation they give
\begin{equation}
\begin{gathered}
 q_1q_2\to k_2\,\ell_2,\qquad p\,\ell_2\to k_1q',\\
 \text{collision: }\ {-}\ii\hbar^3g,\qquad
 \text{cut: }\ \frac{2\pi}{\hbar}\,\Theta(\ell_2^0)\,\delta(x_2),
\end{gathered}
\end{equation}
where
\begin{equation}
 \ell_2=q_1+q_2-k_2,\qquad x_2=\ell_2^2-\mu^2 .
\end{equation}
On shell the energy of this particle is always positive, since one particle cannot decay into three. Adding the second term, we get
\begin{equation}\label{eq:turn}
 2\pi\ii\,\Theta(\ell_2^0)\delta(x_2)
       +\frac1{x_2+\ii0}=\frac1{x_2-\ii0}.
\end{equation}

The response to the created particle indeed runs from its own vertex to the other, and on to one of the annihilated particles. The last term in Eq.~\eqref{eq:fourterms} gives the cut for the other channel. For a single readout a cut reverses a propagator in the same way~\cite[Eq.~(3.26c)]{Asymptotic}. For another six-point amplitude with operators out of time order see Eq.~(2.18) there. Crossing a tree amplitude also reverses the pole prescription on some of its lines~\cite[Eq.~(4.2)]{Crossing}.

\section{Discussion}

We set out to learn about the Magnusian from the time evolution of observables, and all we needed was a case in which nothing happens. The weight of a connected graph enters every response in the same way, so it cancels between any two marks. The Maurer--Cartan equation~\eqref{eq:flat} expresses the remaining difference through smaller graphs, and a single zero at the tail of any arrow then pins down the weight. No other weights would do. However, the same weights also describe the observables that do change.

The Magnusian contains every interaction in the time interval, but an observable sees only those that lead to it. We can read them off the arrows before we do any integral. An interaction that leads nowhere can go with either evolution operator, and the two choices cancel. This is so even with directed cycles, where there is no time order (Appendix~\ref{app:prop1}). On a square the observable sees three of the fourteen ways to draw the arrows. A product of observables sees more, and we need to see how much more.

The Maurer--Cartan equation lets us remove the interactions one by one, and in a product each of them gives one term per run of later readouts. With a single run the odd rule survives. With two we can still add up all the signs, however many times we fold the contour (Theorems~\ref{thm:onefold} and~\ref{thm:binary}). For the squared commutator this gives zero or a power of two, up to a phase, for each choice of black lines at any loop order. With three runs the places for an interaction can add up to $I_w=3$, as we saw in the full correlator of Eq.~\eqref{eq:fivepulse}. Since $p(w)$ depends only on the readouts, the bound holds no matter when the interactions take place. To find a three, black paths between the readouts have to meet at an interaction. The sum over unions of these paths in Eq.~\eqref{eq:anyruns} gives the coefficient of every graph in any order of the readouts, and this is how much more a product sees.

In scattering, the same causal arrows tell us which poles change sides. For the six-point amplitude in Eq.~\eqref{eq:otochannels} only two of the ten do, and we could find them before computing any cuts. For $[A,[B,C]]$ with linear readouts, each allowed cut at one loop leaves a tree of weight one (Sec.~\ref{ss:tworuns}), while at two loops a fully retarded graph can have weight $1/4$ (Appendix~\ref{app:algorithm}). In a similar spirit, unitarity methods obtain Magnus amplitudes by changing the $\ii0$ prescription in the loop integrands of scattering amplitudes~\cite{KimUnitarity}. It would be interesting to combine the two and compute out-of-time-order amplitudes beyond tree level. The logarithm of the $S$-matrix also has infrared poles. A pole may know only some of the time orders as well, and we would like to read them off the arrows.

So far the odd rule has held for each shot, however many times we fold the contour. In deriving this rule we have used the commutativity of the vertex coefficients. This assumption fails, for instance, for successive gluon insertions on a Wilson line. Keeping the Wick contractions central, let the two blocks in Eq.~\eqref{eq:shot} carry matrices $M_1,M_2$. Expanding $(M_1M_2\prod R-M_2M_1\prod B)/\ii$, we find $\{M_1,M_2\}g_j/2$ for odd $j$ and $[M_1,M_2](-1/4)^{j/2}/\ii$ for even $j$, including $j=0$. Interactions later than the observable still cancel, but each graph now needs a separate weight for every order of the matrices. On the line itself the position plays the role of time, and the weights of all colorings appear side by side. We may as well ask what they have in common.

The causal zeros use only the order in time and hold equally well for an oscillator and for a field. For a relativistic field we can say more. In a graph with nonzero black--cut coefficient we can follow black lines from any interaction to a readout. The free commutator vanishes at spacelike separation, so each interaction must lie in the causal past of a readout for the graph to contribute. For a single readout this is the support property of Bogoliubov causality~\cite{BS}. The symmetric contraction can survive at spacelike separation, where the arrow on $C_{\to}$ depends on the frame, so a single time cell need not be Lorentz invariant. In the scattering limit the sum over all cells is, apart from coincident points, since the interaction densities commute at spacelike separation. At coincident points causality leaves local terms undetermined, and this is where renormalization enters~\cite{EG,DF}.

\acknowledgments

We thank Joon-Hwi Kim, Jung-Wook Kim, Sangmin Lee, and Jian-Rong Li for our earlier collaboration on the graph expansion and contraction algebra of the quantum Magnusian \cite{Diagrammar,Hopf}. We used AI models (Claude Opus and ChatGPT Astra) to search the literature, manipulate equations, and generate figures, and to assist with editing and the presentation of proofs. We verified every output independently, and we take full responsibility for the final results.

\appendix
\section{Algorithms for ordered products}\label{app:algorithm}

With $k$ observables we might expect to try all $k^N$ assignments in Eq.~\eqref{eq:assignment}. Instead we go backwards in time and follow the runs of Sec.~\ref{ss:runs}.

Once we pass a vertex, we keep track of its run until we have followed all its incoming lines back to their starting points. As the runs merge we update the records. At each step we add the weights of assignments with the same record. Keeping track of at most $f$ vertices at a time requires at most $p(w)^f$ records.

\paragraph{Red and blue lines.}
Let $l$ and $r$ be the rightmost red and leftmost blue targets of an interaction in the word. By Eq.~\eqref{eq:assignment} its position $j$ satisfies $l\leq j\leq r$. A nonempty monochromatic shot requires equality at just one end. For $l<r$ we can thus choose $l$ with sign $+1$ or $r$ with sign $-1$. If both lie in the same run, the two choices give the same record and cancel. For $l\geq r$ neither is allowed. With only one color we keep its endpoint, and with no outgoing line we get zero. At a readout all red targets must lie to its left and all blue targets to its right. We then activate its position and merge adjacent runs.

\paragraph{Retarded and symmetric lines.}
For $I_w$ we need only the black lines. At an interaction we use Eq.~\eqref{eq:run}. At a readout we count only the sign before activating its position. In either basis this gives the same update for all assignments with the same record.

\paragraph{Three readouts.}
Consider again $ABC$ in Sec.~\ref{sec:example}, or in the scattering limit of Eq.~\eqref{eq:inlimit}~\cite{Asymptotic}. All interactions lie after $b$ and before $a,c$. For the two graphs in Fig.~\ref{fig:binary} we find
\begin{equation}
\begin{array}{@{}l@{\quad}l@{\qquad}l@{\qquad}l@{\qquad}l@{}}
 \text{(a)}&x_y=1+x_u,&\ell=x_y+1+x_u=0,&I_{abc}=2,&\WB_{abc}=1/8,\\[2pt]
 \text{(b)}&x_y=1+x_u,&\ell=1+x_u,&I_{abc}=0,&\WB_{abc}=0 .
\end{array}
\end{equation}
Together with the reversed word, the first gives the double commutator a weight of $1/4$. We find the same weight if we turn the two quadratic readouts into cubic vertices at the same times, each with a line to its own later linear readout. In the second the line out of $b$ ends to its left and no longer enters the sign. The solutions stay the same, but the two terms cancel.

\begin{figure}[!htbp]
\centering
\begin{tikzpicture}[qdiagram,line width=.62pt]
  \foreach \offset/\panel in {0/0,166/1}{
    \begin{scope}[xshift=\offset pt]
      \node[sqv,minimum size=3.9pt] (b) at (-51,24) {};
      \node[dotv,minimum size=3.2pt] (y) at (-22,0) {};
      \node[dotv,minimum size=3.2pt] (u) at (22,0) {};
      \node[sqv,minimum size=3.9pt] (a) at (51,24) {};
      \node[sqv,minimum size=3.9pt] (c) at (51,-24) {};
      \draw[midwayarrow=.55] (y)--(u);
      \draw[midwayarrow=.57] (u)--(a);
      \draw[midwayarrow=.57] (u)--(c);
      \draw[midwayarrow=.337] (y)--(a);
      \draw[midwayarrow=.337] (y)--(c);
      \ifnum\panel=0
        \draw[midwayarrow=.57] (b)--(y);
      \else
        \draw[midwayarrow=.52] (b)--(a);
      \fi
      \node[left=2.6pt] at (b.west) {$b$};
      \node[left=3.6pt,yshift=-.7pt] at (y.west) {$y$};
      \node[right=3.6pt] at (u.east) {$u$};
      \node[right=2.6pt] at (a.east) {$a$};
      \node[right=2.6pt] at (c.east) {$c$};
      \node[anchor=base] at (0,43)
        {\ifnum\panel=0 (a)\quad$b\to y$\else (b)\quad$b\to a$\fi};
      \node at (-40,-41) {$(x_y,x_u)$};
      \node at (8,-41) {$(1,0)$};
      \node at (46,-41) {$(0,1)$};
      \draw[black!70,line width=.35pt] (-65,-49)--(65,-49);
      \node at (-40,-57) {$(-1)^\ell$};
      \node at (8,-57) {$\ifnum\panel=0 +1\else -1\fi$};
      \node at (46,-57) {$+1$};
      \node at (0,-75.75) {$\mathcal W_{abc}=\ifnum\panel=0 1/8\else 0\fi$};
    \end{scope}}
\end{tikzpicture}
\caption{\label{fig:binary}The same two solutions add in (a) and cancel in (b).}
\end{figure}

If $u$ alone has even black out-degree among the interactions, iterating Eq.~\eqref{eq:mod} at the others counts black paths modulo two, stopping at $a$ or $c$. We need an odd number from $u$ to $c$ to solve the equation at $u$ and an odd number from $b$ to $u$ to cancel the remaining sign in Eq.~\eqref{eq:phase}. The sum is then plus or minus two, and otherwise it vanishes.

All the terms can even have the same sign. Let $b$ send one line to each of $N$ interactions, and let each of these send one line to $a$ and one to $c$. Every row of Eq.~\eqref{eq:mod} is then satisfied, and we find
\begin{equation}
 s_b=\sum_{j=1}^N x_{v_j},\qquad \ell=N\ \ (\mathrm{mod}\ 2),\qquad
 I_{abc}=(-2)^N,\qquad \WB_{abc}=2^{-N} .
\end{equation}
Deleting one of the lines out of $b$ flips half the signs and the sum vanishes.

\section{Causal roots on formal graphs}\label{app:prop1}

We prove Proposition~\ref{prop:root} for arbitrary finite red--blue directed graphs, allowing cycles, tadpoles and parallel lines. On an uncolored graph $Q$, with all arrows treated as red, put
\begin{equation}
 a(Q)=\ind_{\{Q\ {\rm acyclic}\}},\qquad
 c(Q)=(\N\eps)(Q)=(-1)^{|V(Q)|}\ind_{\{E(Q)=\varnothing\}} .
\end{equation}
In particular $a(\varnothing)=1$. We claim that
\begin{equation}\label{eq:sinks}
 c\wk a=1_\diamond,\qquad (c\wk\dd a)(Q;v)=R(Q,v).
\end{equation}
Indeed, let $L$ be the vertex set of the left factor in Eq.~\eqref{eq:wick}. It must be edgeless, and every crossing arrow must point into $L$. Together these conditions say exactly that $L\subseteq\sink(Q)$. Removing sinks leaves every directed cycle intact, including a tadpole. Thus $a(Q\setminus L)=a(Q)$ and
\begin{equation}
 (c\wk a)(Q)=a(Q)\sum_{L\subseteq\sink(Q)}(-1)^{|L|}.
\end{equation}
Every nonempty acyclic graph has a sink, proving the first identity. For the coefficient of $\theta_v$ in the second identity the mark must lie in the right factor. Hence
\begin{equation}
 (c\wk\dd a)(Q;v)=a(Q)\sum_{L\subseteq\sink(Q)\setminus\{v\}}(-1)^{|L|}.
\end{equation}
Since $Q$ contains $v$, this is one precisely when $Q$ is acyclic with unique sink $v$, and zero otherwise.

Now apply the deletion map $\Ds$ of Eq.~\eqref{eq:delete}. It preserves the Wick unit and product, commutes with $\dd$ and $\N$, and sends $\eps$ to $\bchar$, as seen in Sec.~\ref{ss:sink}. Indeed, in a fixed split a blue arrow from right to left cancels between retention and deletion, while one from left to right must be deleted. This imposes precisely the reversed-blue crossing rule. The internal choices factor and the vertex set is unchanged. Only $T=\varnothing$ can give an edgeless graph, and it does so exactly when there are no red lines. In particular $\Ds c=\N\bchar$. Let $n=|\V|$. Reading the singleton factors of $X^{\diamond n}$ from right to left gives precisely the linear extensions of $\redg$, one split for each extension. A tadpole rules out its singleton. Dividing by $n!$, we obtain $\ex(X)=\ee$, including the empty order. Thus Lemma~\ref{lem:compat} and Eq.~\eqref{eq:unmarked} give
\begin{equation}
 \UU_\omega\linv=\N\T_\omega\ex(X)=\N(\ee*\omega)=\N\bchar .
\end{equation}
Applying $\Ds$ to the first identity of Eq.~\eqref{eq:sinks} gives $\UU_\omega\linv\wk(\Ds a)=1_\diamond$. Multiplying on the left by $\UU_\omega$ gives $\Ds a=\UU_\omega$. By Eq.~\eqref{eq:MC} and the second identity of Eq.~\eqref{eq:sinks}, we have
\begin{equation}
 H_\omega=(\Ds c)\wk\dd(\Ds a)=\Ds(c\wk\dd a)=\Ds R .
\end{equation}
This is Eq.~\eqref{eq:root}. A time graph containing $v$ has at least one sink, and deletion preserves every original sink. Thus only a graph with unique sink $v$ can contribute. Each other vertex must retain an outgoing line. The signed choices at distinct tails are independent and sum to $1$ for a red shot, $-1$ for a blue shot and $0$ for a mixed shot. This proves the second assertion.

\section{Cuts in the six-point amplitude}\label{app:cuts}

We derive the factors in Eqs.~\eqref{eq:otoamp} and~\eqref{eq:turn}. In $-ACB$ the two evolutions between $A$ and $C$ cancel, and since a one-particle state does not evolve we are left with minus the ordinary amplitude. Exchanging the two vertices cancels the $2!$ of the Dyson series, and the choice of slots cancels both factors of $4!$. Each of the six external contractions gives $\hbar$ and the internal line gives $\ii\hbar$ times its Feynman denominator, so the prefactor is
\begin{equation}
 -\Big(\frac{-\ii g}{\hbar}\Big)^2\hbar^6\,(\ii\hbar)=\ii\hbar^5g^2 .
\end{equation}

In $ABC$ the operators $S\,a_p^\dagger\,S^{-1}a_{k_2}S$ stand between $\langle0|a_{q'}a_{k_1}$ and $|q_1q_2\rangle$. If the $S$ on the right is the identity, $a_{k_2}$ contracts with an incoming particle. If the one on the left is, $a_p^\dagger$ contracts with an outgoing one. Neither term is connected. At this order each $S$ thus supplies one vertex and $S^{-1}$ none. Since the vacuum is stable and one particle cannot decay into three, the first collision absorbs both incoming particles and the second emits both outgoing ones. Once $k_2$ is removed, a single particle runs between them.

Each collision gives $(-\ii g/\hbar)\hbar^4=-\ii\hbar^3g$. By Eq.~\eqref{eq:otonorm} the sum over the intermediate particle turns one of the two momentum delta functions into the cut
\begin{equation}
 \int\frac{\dd^{d-1}\ell}{\hbar\,(2\pi)^{d-1}\,2\ell^0}\,(2\pi)^d\delta^{(d)}(\ell-\ell_2)
 =\frac{2\pi}{\hbar}\,\Theta(\ell_2^0)\,\delta(x_2).
\end{equation}
Dividing by the prefactor above, we find the factor in Eq.~\eqref{eq:turn},
\begin{equation}
 \frac{(-\ii\hbar^3g)^2}{\ii\hbar^5g^2}\cdot\frac{2\pi}{\hbar}=2\pi\ii .
\end{equation}

Interchanging $k_1$ and $k_2$ gives the cut in $CBA$ with the same factor. In $-BCA$ the created particle contracts directly with the outgoing one, so this term is disconnected. The channel with internal momentum $p+q_1+q_2$ has no pole, since three particles of mass $\mu$ have an invariant mass of at least $3\mu$.

\bibliography{references}

\end{document}